\documentclass[onecolumn,nofootinbib,superscriptaddress,notitlepage,amsmath,amssymb,fleqn,aps,prd,preprintnumbers,10pt]{revtex4-2}
\usepackage[table]{xcolor}
\usepackage{slashed,graphicx,xspace,hyperref}
\usepackage[all]{hypcap}
\usepackage{booktabs,diagbox,multirow}
\usepackage{tikz}
\usepackage[compat=1.1.0]{tikz-feynman}
\tikzfeynmanset{
  warn luatex=false,
  heavy fermion/.style={
    /tikz/double, /tikz/double distance=0.9pt, /tikzfeynman/with arrow=0.55},
  heavy anti fermion/.style={
    /tikz/double, /tikz/double distance=0.9pt, /tikzfeynman/with reversed arrow=0.45},
  every gluon/.append style={/pgf/decoration/segment length=1.9mm, /pgf/decoration/amplitude=1.1mm},
  every photon/.append style={/pgf/decoration/segment length=2.6mm, /pgf/decoration/amplitude=0.6mm},
}
\makeatletter
\ifluatex\else
  \pgfkeys{/graph drawing/node distance/.code={}}
  \pgfkeys{/graph drawing/level distance/.code={}}
  \pgfkeys{/graph drawing/sibling distance/.code={}}
\fi
\makeatother
\newcommand{\eps}{\varepsilon}
\newcommand{\Li}{{\rm Li}_2}
\newcommand{\MSbar}{\overline{\rm MS}}
\newcommand{\st}{\tilde{s}}
\newcommand{\avg}[1]{\langle #1\rangle}

\hypersetup{hidelinks,
  pdfauthor={Benoit Assi,Stefan Hoeche},
  pdftitle={The g->QQbar splitting at next-to-leading order in QCD from color coherence},
  pdfkeywords={QCD, Perturbation Theory}
}

\begin{document}
\preprint{FERMILAB-PUB-26-0913-T, MCNET-26-47}
\title{The \texorpdfstring{\boldmath$g\to Q\bar{Q}$}{g->QQ} splitting at next-to-leading order in QCD from color coherence}
\author{Beno{\^i}t Assi}
\affiliation{Perimeter Institute for Theoretical Physics, Waterloo, ON, N2L 2Y5, Canada}
\affiliation{Department of Physics, University of Toronto and Vector Institute, Toronto, ON, M5S 1A7, Canada}
\author{Stefan H{\"o}che}
\affiliation{Fermi National Accelerator Laboratory, Batavia, IL, 60510, USA}

\begin{abstract}
  The abelian and non-abelian next-to-leading order QCD corrections to gluon to heavy quark
  splitting are computed using an extension of the theory inspired by the Stueckelberg mechanism.
  The reaction is analyzed in the background of a boosted scalar compensator field,
  while a vector field inert under QCD is used to define the transverse polarization sum.
  The compensator models color coherence effects, making the results gauge invariant
  and enabling the use of physical kinematics. The splitting function is defined as 
  a ratio of on-shell squared matrix elements, such that higher-order corrections
  can be obtained with standard one-loop techniques.
  For gluon virtualities above four times the heavy-quark mass the next-to-leading order
  corrections averaged over the decay angle are flat to within one percent. The Coulomb
  terms which dominate near threshold are resummed into a Sommerfeld suppression factor.
\end{abstract}

\maketitle

\section{Introduction}
The splitting of gluons into heavy-flavor quark pairs ($g\to Q\bar{Q}$) is one of the most relevant
reactions at the Large Hadron Collider (LHC). Gluon jets are abundant in LHC final states and are often
produced at high transverse momenta, making the $g\to Q\bar{Q}$ splitting sufficiently likely to provide
corrections to any hard final state. The corresponding QCD uncertainties are large, and the splitting
functions used in resummed QCD predictions are typically considered only at leading order in QCD
perturbation theory. This can affect in particular the correct theory predictions for heavy-flavor
associated production of massive vector bosons ($W/Zb\bar{b}$), top-quark pairs ($t\bar{t}b\bar{b}$),
and Higgs bosons ($hb\bar{b}$), all of which are vital to the success of the LHC experimental
program~\cite{CMS:2016gmz,CMS:2020hmf,ATLAS:2020juj,ATLAS:2021qou, ATLAS:2023cbt, ATLAS:2017fak,
  CMS:2018hnq,CMS:2018uxb,ATLAS:2023qzf, CMS:2022cpr}.

Due to the high relevance of the $Xb\bar{b}$ final states, many of them have been computed to higher
order in QCD perturbation theory~\cite{Dittmaier:2003ej,Dawson:2003kb,FebresCordero:2008ci,
  FebresCordero:2009xzo,Campbell:2011udy,Campbell:2008hh,Forte:2015hba,Forte:2016sja,Forte:2018ovl,
  Bonvini:2015pxa,FebresCordero:2015fgt,Bonvini:2016fgf,Krauss:2017wmx,Figueroa:2018chn}.
In addition, various resummed calculations of radiative effects in heavy-flavor processes
have recently become available~\cite{Craft:2022kdo,Gaggero:2022hmv,Ghira:2023bxr,Dhani:2024gtx,
  Ghira:2025nym,Ghira:2026vzw,Bason:2026hnu,Larkoski:2026kxd}.
The treatment of heavy-quark production in Monte-Carlo event generators has also received
considerable attention~\cite{Norrbin:2000uu,Norrbin:2000zc,Schumann:2007mg,
  Frederix:2011qg,Oleari:2011ey,Cascioli:2013era,Jimenez:2014aa,Hoche:2015sya,
  Krauss:2016orf,Cabouat:2017rzi,Bevilacqua:2017cru,Cormier:2018tog,Bagnaschi:2018dnh,
  Jezo:2018yaf,Hoche:2019ncc,Campbell:2022qmc,Ferencz:2024pay,Frederix:2024sfi}.
Our aim is to extend the available toolkit by providing a crucial ingredient that can inform
all of the above calculations: The higher-order corrections to the gluon splitting to heavy quarks.
The most important question to address in this context is a theoretically meaningful definition
of a $g\to Q\bar{Q}$ splitting. The branching can occur only if the gluon virtuality lies above
the heavy-quark threshold of $2m$, which implies that a field-theoretically consistent definition
of its non-abelian part cannot be obtained from the collinear limit. The common solution of the
quasi-collinear limit places unphysical restrictions on the quark masses, assuming that they scale
with the transverse momenta of the splitting.

In this manuscript we propose a different, field-theoretically consistent and physically meaningful
scheme to compute the $g\to Q\bar{Q}$ splitting probability and higher-order QCD corrections to it.
The new method does not involve kinematical approximations.  There are two relevant ingredients:
First, color conservation requires that a compensating color charge be present to account for
coherent QCD radiation. Second, we note that the Lorentz non-covariant momentum dependence
of the splitting function arises because the dynamical components of asymptotic gluon fields
are purely transverse. This requires a consistent definition of the
polarization sum by means of an auxiliary gauge vector.
These two requirements can be implemented at the level of the Lagrangian by using the Stueckelberg
formalism~\cite{Stueckelberg:1938hvi,Stueckelberg:1938zz} with a boosted scalar compensator field
and a vector field that is inert under the gauge group. It is then possible to define the
$g\to Q\bar{Q}$ splitting function as a ratio of on-shell squared matrix elements, and higher-order
corrections to it can be computed with standard techniques. Most importantly, they can be obtained
without the use of axial gauge conditions in loop diagrams. Our method bears resemblance to a
Grammer-Yennie-type rearrangement~\cite{Grammer:1973db,Yennie:1961ad} and to QCD factorization
techniques~\cite{Libby:1978qf,Ellis:1978ty}, with the compensator momentum as the single
reference vector, which defines a linear gauge. We have checked that it reproduces the known
massless one-loop $g\to q\bar{q}$ and $g\to gg$ splitting functions~\cite{Kosower:1999rx,Bern:1999ry}.
In the abelian case we obtain the well-known K{\"a}ll{\'e}n-Sabry result for the fourth order vacuum
polarization~\cite{Kallen:1955fb,Jersak:1981sp,Schwinger:1989ka,Chetyrkin:1996cf,Kiyo:2009gb}.

The manuscript is organized as follows: Section~\ref{sec:method} explains the  details of the
method. Section~\ref{sec:one-loop} presents the one-loop calculation, with the first phenomenological
predictions shown in Sec.~\ref{sec:pheno}. Section~\ref{sec:outlook} discusses possible applications
and presents an outlook.

\section{The method}
\label{sec:method}
In this section we discuss the physical constraints and the Stueckelberg construction that arises
from them. The context is defined by Refs.~\cite{Campbell:2025lrs,Hoche:2025vto,Hoche:2025anb,
  Campbell:2026aqe}, which proposed a new formalism for the decomposition of QCD splitting functions
into scalar radiators and spin-dependent remainders, as well as its first phenomenological application. 

\subsection{Polarization tensors in axial gauges}
\label{sec:gy}
Many calculations of QCD splitting processes make use of the correspondence between the light-like
axial gauge and the effect of a light-like Wilson line, acting as a compensator for the color charge
of the initiator parton in the branching process~\cite{Curci:1980uw,Furmanski:1980cm,Collins:1989gx}.
This can be expressed through a factorized form of the gluon polarization tensor:
\begin{equation}\label{eq:pol_tensor_llax}
    d^{\mu\nu}(p,\bar{n})=-D^{\mu\rho}(p,\bar{n})D^\nu_{\;\;\rho}(p,\bar{n})\;,
    \qquad\text{where}\qquad
    D^{\mu\nu}(p,\bar{n})=-g^{\mu\nu}+p^\mu\frac{\bar{n}^\nu}{p\bar{n}}\;,
\end{equation}
for $\bar{n}^2=0$. It is apparent that when $D^{\mu\nu}$ acts on a QCD vertex, the component
proportional to $p^\mu$ will trigger the elementary Ward identities, which will effectively
decouple the vector boson described by $d^{\mu\nu}$ and attach it instead to the light-like Wilson
line in the direction $\bar{n}^\nu$. For light-like axial gauges this correspondence is sufficient,
because $d^{\mu\nu}_\perp(p,\bar{n})=-d^{\mu\rho}(p,\bar{n})d^\nu_{\;\;\rho}(p,\bar{n})$ is
a physical spin sum for an off-shell gluon initiator in $g\to Q\bar{Q}$~\cite{Catani:1999ss}.
However, the denominator $p\bar{n}$ creates spurious collinear poles that require the
Mandelstam-Leibbrandt prescription for a consistent calculation~\cite{Mandelstam:1982cb,
  Leibbrandt:1983pj}. A temporal axial gauge would be preferable~\cite{Ellis:1978ty,Sterman:1986aj},
as it allows for a clean extraction of the collinear effects along $p^\mu$ by implementing
a dead cone~\cite{Dokshitzer:1991fd} around the gauge vector $n^\mu$.
The naive correspondence of a massive scalar to a gauge vector fails however,
because the squared numerator of the gluon propagator in the temporal axial gauge does not
correspond to a physical (i.e.\ purely transverse) polarization sum. This sum would require
the gauge vector in $D^{\mu\nu}(p,\bar{n})$ to be replaced by
\begin{equation}\label{eq:pol_tensor_tlax}
    \bar{n}^\nu(p,n)=\frac{1}{v_{p,n}}\bigg[n^\nu-\frac{n^2}{pn}\frac{p^\nu}{1+v_{p,n}}\bigg]\;,
    \qquad\text{where}\qquad
    v_{p,n}=\sqrt{1-\frac{p^2n^2}{(pn)^2}}\;.
\end{equation}
The on-shell shift $n^\mu\to\bar{n}^\mu$ is acceptable in the calculation of leading order
splitting functions, but the difference in gluon propagator virtualities can make it inconsistent
at higher orders where the light-like vector $\bar{n}(p,n)$ depends non-trivially on the propagator.
One such situation occurs in the non-abelian corrections to $g\to Q\bar{Q}$. The next-to-leading order
splitting function with timelike $n$ can therefore not be obtained from a naive extension of the
results in a light-like axial gauge. A better way to approach the problem is inspired by
the treatment of infrared divergences in the Grammer-Yennie method~\cite{Grammer:1973db}
and the eikonal decomposition of Refs.~\cite{Libby:1978qf,Ellis:1978ty}. They isolate
the infrared-singular components of radiative corrections by separating from the polarization
sum a longitudinal part. For a single reference momentum $n$, this can be achieved by a
split of the polarization tensor in a form similar to Eq.~\eqref{eq:pol_tensor_llax}:
\begin{equation}\label{eq:pol_tensor_gy}
    \bar{D}^{\mu\nu}(p,n)=-g^{\mu\nu}+p^\mu S^\nu(n,p)\;,
    \qquad\text{where}\qquad
    S^\nu(n,p)=\frac{2n^\nu+p^\nu}{2np+p^2}\;.
\end{equation}
The corresponding polarization sum,
\begin{equation}\label{eq:dbarGY}
  \bar{d}^{\mu\nu}(p,n)=-\bar{D}^{\mu\rho}(p,n)\,\bar{D}^{\nu\sigma}(p,n)\,g_{\rho\sigma}\;,
\end{equation}
is transverse to $S^\nu(n,p)$ and free of collinear poles for $n^2>0$.
A physical interpretation of Eq.~\eqref{eq:pol_tensor_gy} is obtained as follows: When multiplying
a QCD vertex the term $p^\mu S^\nu(n,p)$ triggers the elementary Ward identity, decoupling the 
emitted gluon from the color charge and attaching it instead to the scalar of momentum $n^\nu$.
Together with the term $-g^{\mu\nu}$ that preserves the original vertex and propagator, this creates
the  expression for a dipole current, which is a minimal extension of the vertex times propagator
to a gauge invariant operator. Unlike approaches based on Wilson lines, Eq.~\eqref{eq:dbarGY}
includes all recoil corrections. Our goal is to make this picture manifest at the Lagrangian level.

\subsection{Lagrangian formulation}
\label{sec:model}
We begin with the QCD Lagrangian:
\begin{equation}\label{eq:LQCD}
  \begin{split}
  \mathcal{L}_{\rm QCD}=&\;-\frac{1}{4}F^a_{\mu\nu}F^{a\,\mu\nu}+\sum_{i\in q}\bar{\psi}_i\,(i\slashed{D}-m_i)\,\psi_i\;,
  \end{split}
\end{equation}
where $F^a_{\mu\nu}$ is a gluon field strength tensor with adjoint color label $a$,
$\psi_i$ is a quark field of flavor $i$, and $D_\mu=\partial_\mu+ig_s\hat{\bf T}^aA^a_\mu$
is the covariant derivative, with $\hat{\bf T}^a$ the color charge operator of~\cite{Bassetto:1983mvz}.
The Stueckelberg approach is implemented by adding the color octet scalar, $S^a$, of mass $\sqrt{n^2}$.
In addition, we require a vector with field strength $B_{\mu\nu}$, which we call a photon for simplicity.
It is required only to define the polarization states of the splitting tensor. The scalar, photon and gluon
have a single effective coupling of mass dimension $-1$, which carries a form factor that makes the hard
vertex in Sec.~\ref{sec:one-loop} a homogeneous function of degree zero in the momenta.
This defines the Lagrangian for our Stueckelberg model of gluon splittings:
\begin{equation}\label{eq:LStueckelberg}
  \mathcal{L}_{g\to Q\bar{Q}}=\mathcal{L}_{\rm QCD}
  +\frac{1}{2}\Big[(D_\mu S)^a(D^\mu S)^a-n^2 S^aS^a\Big]+c\,S^aF^a_{\mu\nu}\,\mathcal{B}^{\mu\nu}\;.\\
\end{equation}
Here, $\mathcal{B}^{\mu\nu}=\sqrt{n^2}(2v\partial)^{-1}\,B^{\mu\nu}$ is the field strength of the
photon times a form factor, $v^\mu$ is the four-velocity of the scalar, and $c$ is the coupling constant.
As the form factor acts only on a neutral field, no covariant derivative and no additional vertices are needed.
In our calculations, the vector will be an on-shell external state, so that the form factor is a common factor
of all Feynman diagrams, to all orders in the strong coupling. The velocity is equivalent to the velocity label
of a heavy-scalar effective theory. The interaction term $S^aF^a_{\mu\nu}\,\mathcal{B}^{\mu\nu}$ generates
two vertices, a three-particle term $S\gamma g$ and the seagull term $S\gamma gg$ which is required
for QCD gauge invariance.
Because of the form factor, the $S\gamma g$ interaction term depends on the photon momentum
only through its direction. For an on-shell photon of momentum $q$ and polarization $\varepsilon$
it is proportional to $q_\mu F^{a\,\mu\nu}\varepsilon_\nu$, the light-cone projection of the
field strength that enters the operator definition of the gluon distribution
function~\cite{Collins:1981uw}. In the limit $n^2\to\infty$ at fixed $v$, the scalar
vertex times propagator becomes $S^\nu(n,p)\to v^\nu/(vp)$, and the scalar acts as a
timelike Wilson line that enters from past infinity and ends at the interaction vertex.
Our model therefore defines the splitting function through an operator similar to that of
parton distributions, with the Wilson line replaced by a timelike compensator of finite mass,
which accounts for recoil corrections in a systematic fashion. This is similar to supplementing
the classical Li{\'e}nard-Wiechert potential~\cite{Lienard:1998aa,Wiechert:1900aa}, which assumes
a prescribed trajectory, with the radiation-reaction corrections from the Landau-Lifshitz
approximation~\cite{Landau:1987gn}.

Consider now the scalar field described by fluctuations around a plane-wave solution with momentum $n^\mu$:
\begin{equation}\label{eq:scalar_wf}
  S^a(x)=e^{-in x}\,\big(\langle S^a\rangle+\Sigma^a(x)\big)+h.c.\;,
\end{equation}
where $\langle S^a\rangle$ is a constant color octet. The equation $(D^2+n^2)S=0$ for the scalar
in the gluon background, linearized in $\Sigma$ and $A$, gives in momentum space
\begin{equation}\label{eq:scalar_dynamical}
  \Sigma^a(p)=ig_s\,f^{abc}\langle S^c\rangle\, S^\nu(n,p)\,A^b_\nu(p)\;.
\end{equation}
The interpretation of Eq.~\eqref{eq:scalar_dynamical} is as follows: Fluctuations of the scalar
field relative to its expectation value are generated by the minimal coupling to the gluon field.
Longitudinal modes of the gluon field are compensated in the scalar fluctuations by means of
$p_\nu S^\nu(n,p)=1$, and the dressed field $\mathcal{A}_\mu(p)=A_\mu(p)-p_\mu\,S^\nu(n,p)A_\nu(p)$
is gauge invariant at linear order. We can then establish the connection to Eq.~\eqref{eq:pol_tensor_gy}.
It defines the polarization tensor in Eq.~\eqref{eq:dbarGY},
which corresponds to the linear gauge condition $(2n+p)_\mu A^\mu(p)=0$ that can be satisfied
by $\Sigma^a=0$. The Stueckelberg compensator becomes purely kinematical in this case
and decouples from tree-level amplitudes which only contain a single scalar-gluon coupling.
Note that we only use this picture as an analogy to obtain a physical interpretation.
The Lagrangian in Eq.~\eqref{eq:LStueckelberg} is of course invariant under QCD gauge
transformations. To quantize it, we use the Background Field Method, which splits the gluon field
into a background and a quantum component, $A^a_\mu=\mathcal{G}^a_\mu+G^a_\mu$. The gauge of the
quantum field is fixed using the background-covariant condition~\cite{Abbott:1980hw,Abbott:1983zw}
\begin{equation}\label{eq:LGF_BFM}
  \mathcal{L}_{\rm GF}+\mathcal{L}_{\rm ghost}
  =-\frac{1}{2\xi}\,\big(D^\mu[\mathcal{G}]\,G_\mu\big)^a\big(D^\nu[\mathcal{G}]\,G_\nu\big)^a
  +\big(D^\mu[\mathcal{G}]\,\bar{c}\big)^a\big(D_\mu[\mathcal{G}+G]\,c\big)^a\;,
\end{equation}
where $(D_\mu[X]\,\phi)^a=\partial_\mu\phi^a-g_sf^{abc}X^b_\mu\phi^c$ is the covariant
derivative in the adjoint representation with the gauge field $X$.
Equation~\eqref{eq:LGF_BFM} retains invariance under gauge transformations
of the background field, so that the one-loop vertex functions satisfy
QED-like Ward identities. The ghosts couple to $\mathcal{G}$ and $G$, but neither
to the Stueckelberg scalar nor to the photon, and matrix elements between
on-shell states with physical polarizations are the same as in a
conventional covariant gauge. For practical calculations we use $\xi=1$.

\subsection{Gauge mechanism in the Stueckelberg inspired model}
\label{sec:gauge_mechanism}
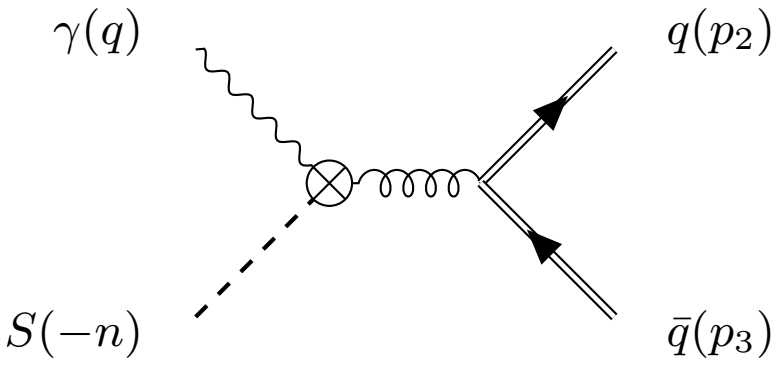
\begin{figure}[t]
\centering
\begin{tikzpicture}
  \begin{feynman}
    \vertex[crossed dot, minimum size=3mm] (h) at (0, 0.5) {};
    \vertex[label=left:$S(-n)$] (s)  at (-1, -0.5) {};
    \vertex (g)  at (1,0.5);
    \vertex[label=right:$q(p_2)$] (q)  at (2, 1.5) {};
    \vertex[label=right:$\bar{q}(p_3)$] (qb) at (2, -0.5) {};
    \vertex[label=left:$\gamma(q)$] (a)  at (-1, 1.5) {};
    \diagram* {
      (s)  -- [scalar, thick]       (h),
      (g)  -- [gluon]               (h),
      (g)  -- [heavy fermion]       (q),
      (qb) -- [heavy fermion]       (g),
      (h)  -- [photon]              (a),
    };
  \end{feynman}
\end{tikzpicture}
\caption{The leading-order process in the Stueckelberg model for gluon splitting
to heavy quarks.}
\label{fig:born}
\end{figure}
Before continuing with the computation of the splitting functions,
we establish the correspondence of our model to the approach
of Refs.~\cite{Catani:1999ss,Campbell:2025lrs,Hoche:2025vto}.
Consider the process depicted in Fig.~\ref{fig:born}, where the Stueckelberg
scalar of momentum $-n$ decays into an off-shell gluon and an on-shell photon,
and the gluon splits into a heavy-quark pair of momenta $p_2$ and $p_3$, with
the photon of momentum $q$ taking the recoil. Let the polarization tensor of the
photon be defined as in Eq.~\eqref{eq:pol_tensor_llax}. The matrix element for
this reaction is gauge invariant. We are therefore free to choose a gauge vector
$\bar{n}^\mu$ for the photon that coincides with the on-shell projection
of the momentum $p^\mu_{23}$:
\begin{equation}\label{eq:gauge_correspondence}
  \bar{n}^\mu\to \bar{p}_{23}^\mu(q)=p_{23}^\mu-\frac{p_{23}^2}{2p_{23}q}\,q^\mu\;.
\end{equation}
Inserting this into Eq.~\eqref{eq:pol_tensor_llax} gives
\begin{equation}\label{eq:gauge_correspondence_factorized}
  d^{\mu\nu}(q,\bar{n})\to -g^{\mu\nu}+\frac{p_{23}^\mu q^\nu
    +p_{23}^\nu q^\mu}{p_{23}q}-\frac{p_{23}^2}{(p_{23}q)^2}\,q^\mu q^\nu
  =-d^{\mu\rho}(p_{23},q)d^{\nu}_{\;\rho}(p_{23},q)\;.
\end{equation}
The operator $S^aF^a_{\mu\nu}{\cal B}^{\mu\nu}$ in Eq.~\eqref{eq:LStueckelberg}
creates two vertices, a three-point interaction and a seagull with respect to QCD.
The diagram in Fig.~\ref{fig:born} contains only the three-point term, and the
corresponding expression for the hard vertex is
\begin{equation}\label{eq:Vhard}
  H^{\mu\rho}(-q,p_{23})\varpropto-g^{\mu\rho}+\frac{p_{23}^\mu q^\rho}{p_{23}q}
  =D^{\mu\rho}(p_{23},q)\;,
\end{equation}
where $\mu$ is the Lorentz index of the photon and $\rho$ that of the gluon.
Factorizing the polarization tensors $d^{\mu\rho}(p_{23},q)$ and
$d^{\nu}_{\;\rho}(p_{23},q)$ in Eq.~\eqref{eq:gauge_correspondence_factorized}
according to Eq.~\eqref{eq:pol_tensor_llax}, and assigning one tensor
$D^{\mu\sigma}(p_{23},q)$ each to the hard vertices of the amplitude
and its complex conjugate, produces precisely the definition of the
spin-dependent splitting function that was used in
Ref.~\cite{Catani:1999ss}\footnote{This technique has also been used
  in Sec.~II~E of Ref.~\cite{Campbell:2026aqe} to factorize the spin-dependent
  NLO corrections.}.
In the notation of Ref.~\cite{Hoche:2025vto}, the squares of the matrix elements
in Eq.~\eqref{eq:pgq_lo_avg} are then transverse projections of the gluon
current, $J_\mu$, in a Dyson-Schwinger~\cite{Schwinger:1951ex,Dyson:1949ha}
or Berends-Giele type approach~\cite{Berends:1987me,Berends:1988yn,Berends:1990ax}.
We have, up to constant factors:
\begin{equation}\label{eq:massive_splittings_recursive}
  \begin{split}
    |{\cal M}(S\to\gamma Q\bar{Q})|^2\varpropto&\;d_{\mu\nu}(p_{23},q)\,
    \big[d^{\mu\rho}(p_{23},q)J_\rho(\{p_2,p_3\})
    J_\sigma^{\dagger}(\{p_2,p_3\})
    d^{\sigma\nu}(p_{23},q)\big]\;,\\
    |{\cal M}(S\to\gamma g)|^2\varpropto&\;-
    d^{\kappa\lambda}(\bar{p}_{23}(q),q)
    J_\lambda(\{\bar{p}_{23}(q)\})
    J_\tau^{\dagger}(\{\bar{p}_{23}(q)\})
    d^{\tau}_{\;\;\kappa}(\bar{p}_{23}(q),q)\;.
  \end{split}
\end{equation}
This means in particular that the spin-average of Eq.~(3) of Ref.~\cite{Hoche:2025vto}
is identical to our Eq.~\eqref{eq:pgq_lo} below, as long as their $\bar{n}$ is chosen
to be our $q$. The momentum $n$ of the Stueckelberg scalar is unrestricted, therefore
it is always possible to define $q$ in this manner. The advantage of the
technique is that it can straightforwardly be extended to higher orders in QCD.
In particular, no loop integrals in axial gauges will be required, because all
results are gauge invariant. Kinematical approximations are not required either,
because all expressions are derived from on-shell matrix elements.

\section{The \texorpdfstring{\boldmath $g\to Q\bar{Q}$}{g->QQ} splitting function}
\label{sec:one-loop}
In this section we use the model constructed above to define the splitting function
for gluons into heavy quarks at leading and next-to-leading order in QCD. We will
compute the complete virtual and real-emission corrections. We leave the embedding
into a particular resummation scheme (such as a parton shower) to future work,
because it will require the definition of scheme-dependent factorization counterterms.
The novelty in our calculation stems from the fact that a consistent NLO calculation
for the splitting is possible and consistent with the way that conventional leading-order
and tree-level next-to-leading order splitting functions are obtained~\cite{Catani:1999ss}.

The spin-averaged leading-order $g\to Q\bar{Q}$ splitting function is defined as
\begin{equation}\label{eq:pgq_lo_avg}
  P_{gQ}(z_2,z_3,\mu_Q)=\frac{p_{23}^2}{8\pi\alpha_s\mu^{2\eps}}
  \frac{|{\cal M}(S\to\gamma Q\bar{Q})|^2}{|{\cal M}(S\to\gamma g)|^2}\;.
\end{equation}
Here, we have defined the light-cone momentum fractions
$z_{2/3}=(p_{2/3}q)/(p_{23}q)$ and the scaled quark mass $\mu_Q^2=m^2/p_{23}^2$.
We can eliminate one of the momentum fractions by symmetry of the final state
and obtain~\cite{Dhani:2023uxu,Hoche:2025vto}
\begin{equation}\label{eq:pgq_lo}
  P_{gQ}(z,\mu_Q)=T_R\,\bigg(1-\frac{2z(1-z)-2\mu_Q^2}{1-\eps}\bigg)\;,
\end{equation}
where $z$ is either $z_2$ or $z_3$.
We emphasize that this result is defined with respect to light-cone momentum
fractions, which are projections of the heavy-quark momenta onto the momentum
of the photon. It can be rewritten in terms of the decay angle
$\theta$~\cite{Jimenez:2014aa,Sjostrand:2014aa}:
\begin{equation}\label{eq:pgq_lo_angle}
    P_{gQ}(\theta,\mu_Q)=T_R\,\bigg(1-\frac{(1-4\mu_Q^2)\sin^2\theta}{2(1-\eps)}\bigg)\;,
    \qquad\text{where}\qquad
    \theta=\arccos\frac{2z-1}{\sqrt{1-4\mu_Q^2}}\;.
\end{equation}
If one wants to define the splitting function in terms of
energy fractions $\zeta_{2/3}=(p_{2/3}n)/(p_{23}n)$ instead, the relation
\begin{equation}
  z_i=\bigg(\zeta_i-\frac{p_{23}^2}{n^2+p_{23}^2}\bigg)\frac{n^2+p_{23}^2}{n^2-p_{23}^2}
\end{equation}
has to be used to convert back to light-cone momenta. While this does not play
a role in the quasi-collinear limit $p_{23}^2\ll n^2$, it is relevant in the region
of phase space where the momenta of the quarks are appreciable compared to the
hard scale, $\sqrt{n^2}$.

\subsection{Next-to-leading order QCD corrections}
\label{sec:nlo_corrections}
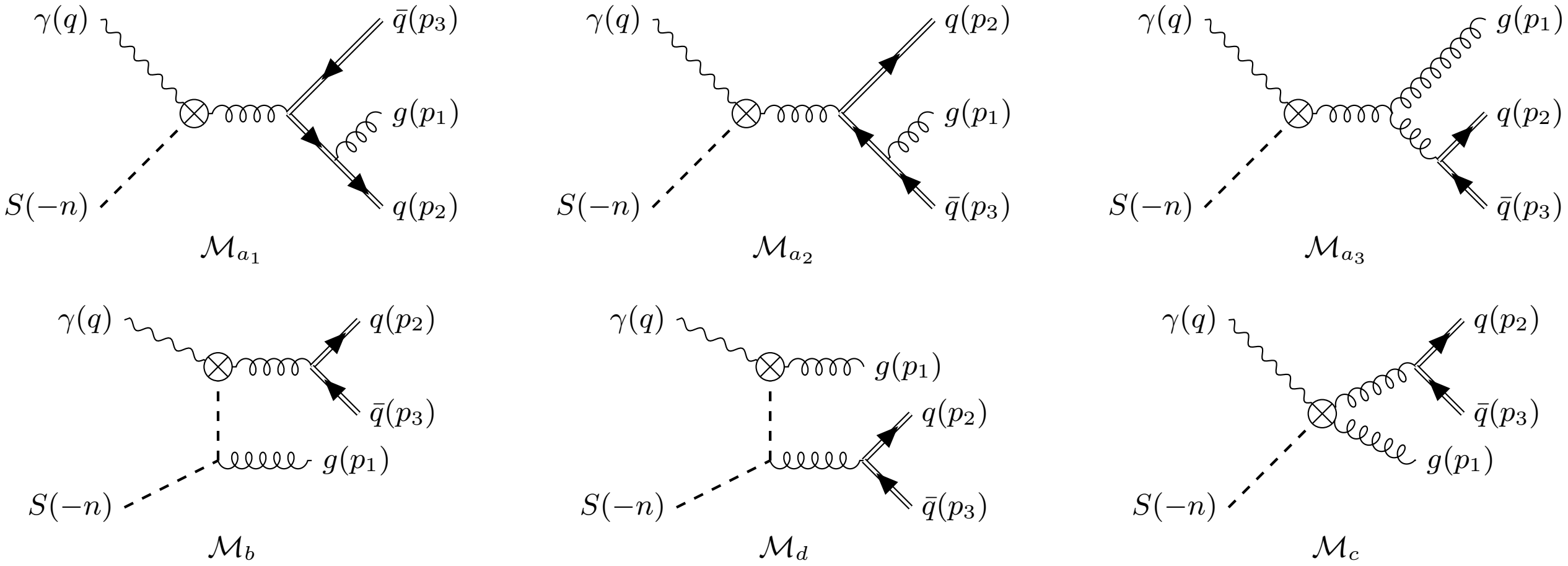
\begin{figure}[t]
\begin{tabular}{@{}c@{\hspace{8mm}}c@{\hspace{8mm}}c@{}}
\begin{tikzpicture}[baseline={(0,0)}]
  \begin{feynman}
    \vertex[label=left:{$S(-n)$}]         (s)  at (-1, -0.5);
    \vertex[crossed dot, minimum size=3mm] (h) at (0, 0.5) {};
    \vertex                               (g)  at (1, 0.5);
    \vertex                               (v)  at (1.5, 0);
    \vertex[label=right:{$g(p_1)$}]       (g1) at (2, 0.5);
    \vertex[label=right:{$q(p_2)$}]       (q)  at (2, -0.5);
    \vertex[label=right:{$\bar{q}(p_3)$}] (qb) at (2, 1.5);
    \vertex[label=left:{$\gamma(q)$}]    (a)  at (-1, 1.5);
    \diagram* {
      (s)  -- [scalar, thick] (h),
      (g)  -- [gluon]         (h),
      (g) -- [heavy fermion]  (v)  -- [heavy fermion] (q),
      (g1)  -- [gluon]        (v),
      (qb) -- [heavy fermion] (g),
      (h)  -- [photon]        (a),
    };
  \end{feynman}
\end{tikzpicture} &
\begin{tikzpicture}[baseline={(0,0)}]
  \begin{feynman}
    \vertex[label=left:{$S(-n)$}]         (s)  at (-1, -0.5);
    \vertex[crossed dot, minimum size=3mm] (h) at (0, 0.5) {};
    \vertex                               (g)  at (1, 0.5);
    \vertex                               (v)  at (1.5, 0);
    \vertex[label=right:{$g(p_1)$}]       (g1) at (2, 0.5);
    \vertex[label=right:{$q(p_2)$}]       (q)  at (2, 1.5);
    \vertex[label=right:{$\bar{q}(p_3)$}] (qb) at (2, -0.5);
    \vertex[label=left:{$\gamma(q)$}]    (a)  at (-1, 1.5);
    \diagram* {
      (s)  -- [scalar, thick] (h),
      (g)  -- [gluon]         (h),
      (g) -- [heavy fermion]  (q),
      (g1)  -- [gluon]        (v),
      (qb) -- [heavy fermion] (v)  -- [heavy fermion] (g),
      (h)  -- [photon]        (a),
    };
  \end{feynman}
\end{tikzpicture} &
\begin{tikzpicture}[baseline={(0,0)}]
  \begin{feynman}
    \vertex[label=left:{$S(-n)$}]         (s)  at (-1, -0.5);
    \vertex[crossed dot, minimum size=3mm] (h) at (0, 0.5) {};
    \vertex                               (g)  at (1, 0.5);
    \vertex                               (v)  at (1.5, 0);
    \vertex[label=right:{$g(p_1)$}]       (g1) at (2, 1.5);
    \vertex[label=right:{$q(p_2)$}]       (q)  at (2, 0.5);
    \vertex[label=right:{$\bar{q}(p_3)$}] (qb) at (2, -0.5);
    \vertex[label=left:{$\gamma(q)$}]    (a)  at (-1, 1.5);
    \diagram* {
      (s)  -- [scalar, thick] (h),
      (g)  -- [gluon]         (h),
      (g1) -- [gluon]         (g),
      (g)  -- [gluon]         (v),
      (qb) -- [heavy fermion] (v)  -- [heavy fermion] (q),
      (h)  -- [photon]        (a),
    };
  \end{feynman}
\end{tikzpicture}\\
$\mathcal{M}_{a_1}$ & $\mathcal{M}_{a_2}$ & $\mathcal{M}_{a_3}$\\[3mm]
\begin{tikzpicture}[baseline={(0,0)}]
  \begin{feynman}
    \vertex[label=left:{$S(-n)$}]         (s)  at (-1, -0.5);
    \vertex                               (e)  at (0, 0);
    \vertex[crossed dot, minimum size=3mm] (h) at (0, 1) {};
    \vertex                               (g)  at (1, 1);
    \vertex[label=right:{$g(p_1)$}]       (g1) at (1, 0);
    \vertex[label=right:{$q(p_2)$}]       (q)  at (1.5, 1.5);
    \vertex[label=right:{$\bar{q}(p_3)$}] (qb) at (1.5, 0.5);
    \vertex[label=left:{$\gamma(q)$}]    (a)  at (-1, 1.5);
    \diagram* {
      (s)  -- [scalar, thick] (e) -- [scalar, thick] (h),
      (e)  -- [gluon]         (g1),
      (g)  -- [gluon]         (h),
      (g)  -- [heavy fermion] (q),
      (qb) -- [heavy fermion] (g),
      (h)  -- [photon]        (a),
    };
  \end{feynman}
\end{tikzpicture} &
\begin{tikzpicture}[baseline={(0,0)}]
  \begin{feynman}
    \vertex[label=left:{$S(-n)$}]         (s)  at (-1, -0.5);
    \vertex                               (e)  at (0, 0);
    \vertex[crossed dot, minimum size=3mm] (h) at (0, 1) {};
    \vertex                               (g)  at (1, 0);
    \vertex[label=right:{$q(p_2)$}]       (q)  at (1.5, 0.5);
    \vertex[label=right:{$\bar{q}(p_3)$}] (qb) at (1.5, -0.5);
    \vertex[label=right:{$g(p_1)$}]       (g1) at (1, 1);
    \vertex[label=left:{$\gamma(q)$}]     (a)  at (-1, 1.5);
    \diagram* {
      (s)  -- [scalar, thick] (e) -- [scalar, thick] (h),
      (e)  -- [gluon]         (g),
      (g)  -- [heavy fermion] (q),
      (qb) -- [heavy fermion] (g),
      (g1)  -- [gluon]        (h),
      (h)  -- [photon]        (a),
    };
  \end{feynman}
\end{tikzpicture} &
\begin{tikzpicture}[baseline={(0,0)}]
  \begin{feynman}
    \vertex[label=left:{$S(-n)$}]         (s)  at (-1, -0.5);
    \vertex[crossed dot, minimum size=3mm] (h) at (0, 0.5) {};
    \vertex                               (g)  at (1, 1);
    \vertex[label=right:{$g(p_1)$}]       (g1) at (1, 0);
    \vertex[label=right:{$q(p_2)$}]       (q)  at (1.5, 1.5);
    \vertex[label=right:{$\bar{q}(p_3)$}] (qb) at (1.5, 0.5);
    \vertex[label=left:{$\gamma(q)$}]     (a)  at (-1, 1.5);
    \diagram* {
      (s)  -- [scalar, thick] (h),
      (h)  -- [gluon]         (g1),
      (g)  -- [gluon]         (h),
      (g)  -- [heavy fermion] (q),
      (qb) -- [heavy fermion] (g),
      (h)  -- [photon]        (a),
    };
  \end{feynman}
\end{tikzpicture}\\
$\mathcal{M}_b$ & $\mathcal{M}_d$ & $\mathcal{M}_c$
\end{tabular}
\caption{Real-emission corrections to the $S\to \gamma Q\bar{Q}$ process.}
\label{fig:real-emission}
\end{figure}

In the Stueckelberg inspired approach, the next-to-leading order QCD corrections to the
$g\to Q\bar{Q}$ splitting function are the NLO corrections to the $S\to\gamma Q\bar{Q}$
decay process, based on the Lagrangian of Eq.~\eqref{eq:LStueckelberg}.
The Feynman graphs for the real-emission corrections are depicted in
Fig.~\ref{fig:real-emission}. In the method of Ref.~\cite{Catani:1999ss},
graphs ${\cal M}_{a_1}$, ${\cal M}_{a_2}$ and ${\cal M}_{a_3}$ would be
the only contributions, as graph ${\cal M}_c$ is eliminated by the light-like
axial gauge condition and graphs ${\cal M}_b$ and ${\cal M}_d$ vanish
in the triple-collinear limit. In the linear gauge corresponding to Eq.~\eqref{eq:dbarGY},
graphs ${\cal M}_b$ and ${\cal M}_d$ vanish, but ${\cal M}_c$ contributes
at sub-leading power. This is the effect anticipated in Sec.~\ref{sec:method}:
Diagrams where the scalar compensator couples only to a single gluon vanish
by means of the linear gauge condition.

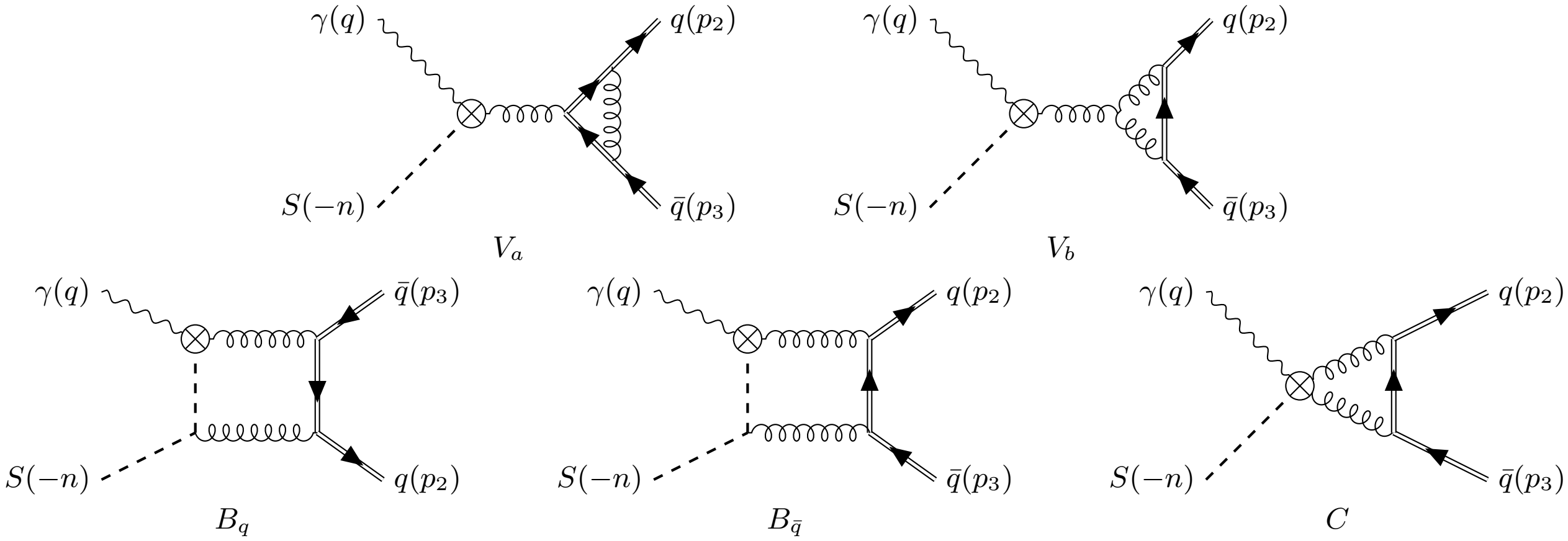
\begin{figure}[t]
\begin{tabular}{@{}c@{}}
\begin{tabular}{@{}c@{\hspace{8mm}}c@{}}
\begin{tikzpicture}[baseline={(0,0)}]
  \begin{feynman}
    \vertex[label=left:{$S(-n)$}]         (s)  at (-1, -0.5);
    \vertex[crossed dot, minimum size=3mm] (h) at (0, 0.5) {};
    \vertex                               (g)  at (1, 0.5);
    \vertex                               (u)  at (1.5,1);
    \vertex                               (d)  at (1.5,0);
    \vertex[label=right:{$q(p_2)$}]       (q)  at (2,1.5);
    \vertex[label=right:{$\bar{q}(p_3)$}] (qb) at (2,-0.5);
    \vertex[label=left:{$\gamma(q)$}]     (a)  at (-1, 1.5);
    \diagram* {
      (s)  -- [scalar, thick] (h),
      (g)  -- [gluon]         (h),
      (g)  -- [heavy fermion] (u) -- [heavy fermion] (q),
      (qb) -- [heavy fermion] (d) -- [heavy fermion] (g),
      (d)  -- [gluon]         (u),
      (h)  -- [photon]        (a),
    };
  \end{feynman}
\end{tikzpicture} &
\begin{tikzpicture}[baseline={(0,0)}]
  \begin{feynman}
    \vertex[label=left:{$S(-n)$}]         (s)  at (-1, -0.5);
    \vertex[crossed dot, minimum size=3mm] (h) at (0, 0.5) {};
    \vertex                               (g)  at (1, 0.5);
    \vertex                               (u)  at (1.5,1);
    \vertex                               (d)  at (1.5,0);
    \vertex[label=right:{$q(p_2)$}]       (q)  at (2,1.5);
    \vertex[label=right:{$\bar{q}(p_3)$}] (qb) at (2,-0.5);
    \vertex[label=left:{$\gamma(q)$}]     (a)  at (-1, 1.5);
    \diagram* {
      (s)  -- [scalar, thick] (h),
      (g)  -- [gluon]         (h),
      (u)  -- [gluon]         (g),
      (g)  -- [gluon]         (d),
      (qb) -- [heavy fermion] (d) -- [heavy fermion] (u) -- [heavy fermion] (q),
      (h)  -- [photon]        (a),
    };
  \end{feynman}
\end{tikzpicture}\\
$V_a$ & $V_b$
\end{tabular}\\[6mm]
\begin{tabular}{@{}c@{\hspace{8mm}}c@{\hspace{8mm}}c@{}}
\begin{tikzpicture}[baseline={(0,0)}]
  \begin{feynman}
    \vertex[label=left:{$S(-n)$}]         (s)  at (-1, -0.5);
    \vertex[crossed dot, minimum size=3mm] (h) at (0, 1) {};
    \vertex                               (g)  at (1.3, 1);
    \vertex                               (u)  at (1.3, 0);
    \vertex                               (e)  at (0, 0);
    \vertex[label=right:{$q(p_2)$}]       (q)  at (2, -0.5);
    \vertex[label=right:{$\bar{q}(p_3)$}] (qb) at (2, 1.5);
    \vertex[label=left:{$\gamma(q)$}]     (a)  at (-1, 1.5);

    \diagram* {
      (s)  -- [scalar, thick] (e) -- [scalar, thick] (h),
      (g)  -- [gluon]         (h),
      (g)  -- [heavy fermion] (u) -- [heavy fermion] (q),
      (qb) -- [heavy fermion] (g),
      (e)  -- [gluon]         (u),
      (h)  -- [photon]        (a),
    };
  \end{feynman}
\end{tikzpicture} &
\begin{tikzpicture}[baseline={(0,0)}]
  \begin{feynman}
    \vertex[label=left:{$S(-n)$}]         (s)  at (-1, -0.5);
    \vertex[crossed dot, minimum size=3mm] (h) at (0, 1) {};
    \vertex                               (g)  at (1.3, 1);
    \vertex                               (u)  at (1.3, 0);
    \vertex                               (e)  at (0, 0);
    \vertex[label=right:{$q(p_2)$}]       (q)  at (2, 1.5);
    \vertex[label=right:{$\bar{q}(p_3)$}] (qb) at (2, -0.5);
    \vertex[label=left:{$\gamma(q)$}]     (a)  at (-1, 1.5);
    \diagram* {
      (s)  -- [scalar, thick] (e) -- [scalar, thick] (h),
      (g)  -- [gluon]         (h),
      (g)  -- [heavy fermion] (q),
      (qb) -- [heavy fermion] (u) -- [heavy fermion] (g),
      (u)  -- [gluon]         (e),
      (h)  -- [photon]        (a),
    };
  \end{feynman}
\end{tikzpicture} &
\begin{tikzpicture}[baseline={(0,0)}]
  \begin{feynman}
    \vertex[label=left:{$S(-n)$}]         (s)  at (-1, -0.5);
    \vertex[crossed dot, minimum size=3mm] (h) at (0, 0.5) {};
    \vertex                               (d)  at (1, 0);
    \vertex                               (u)  at (1, 1);
    \vertex[label=right:{$q(p_2)$}]       (q)  at (2, 1.5);
    \vertex[label=right:{$\bar{q}(p_3)$}] (qb) at (2, -0.5);
    \vertex[label=left:{$\gamma(q)$}]     (a)  at (-1, 1.5);
    \diagram* {
      (s)  -- [scalar, thick] (h),
      (u)  -- [gluon]         (h),
      (h)  -- [gluon]         (d),
      (qb) -- [heavy fermion] (d) -- [heavy fermion] (u) -- [heavy fermion] (q),
      (h)  -- [photon]        (a),
    };
  \end{feynman}
\end{tikzpicture}\\
$B_q$ & $B_{\bar{q}}$ & $C$
\end{tabular}\\
\end{tabular}
\caption{Virtual corrections to the $S\to \gamma Q\bar{Q}$ process that do not factorize
  into a correction to the hard process and the leading-order splitting tensor.}
\label{fig:virtual-corrections}
\end{figure}

The non-trivial virtual corrections are shown in Fig.~\ref{fig:virtual-corrections}.
Diagrams $V_a$ and $V_b$ are corrections to the $g\to Q\bar{Q}$ vertex. They are
known~\cite{Davydychev:2000rt} and are reproduced by our calculation.
In the method of Ref.~\cite{Kosower:1999rx}, the diagrams $B_q$, $B_{\bar{q}}$ and $C$
would be absent, and their effect would be included through the dedicated one-loop
integrals in axial gauge. Diagram $C$ is required by QCD gauge invariance.

We define Born-local virtual and real-emission $K$-factors as follows:
\begin{equation}\label{eq:Kdef}
  \frac{\alpha_s}{2\pi}\,\mathcal{K}_V=\frac{\sum2\,{\rm Re}\big\{\mathcal{M}_3^{(1)}\mathcal{M}_3^*\big\}}{\sum|\mathcal{M}_3|^2}\;,\qquad
  \frac{\alpha_s}{2\pi}\,\mathcal{K}_R=\int{\rm d}\Phi_{+1}\,\frac{\sum|\mathcal{M}_4|^2}{\sum|\mathcal{M}_3|^2}\;,
\end{equation}
where $\mathcal{M}_3^{(1)}$ is the complete, renormalized one-loop amplitude for the process
$S\to\gamma Q\bar{Q}$, and $\mathcal{M}_4$ the amplitude of the real emission process
$S\to\gamma Q\bar{Q}g$. The emission phase space at a fixed Born point ${\rm d}\Phi_{+1}$
depends on a choice for the on-shell kinematics mapping. We perform the calculation
for two different momentum mapping algorithms, which are representative
of some modern parton-shower models~\cite{Campbell:2022qmc}:
\begin{itemize}
\item Radiation kinematics: The massive parton extension~\cite{Assi:2023rbu}
  of the identified particle mapping of Ref.~\cite{Catani:1996vz}.
\item Splitting / dipole kinematics: The dipole momentum mapping of
  Ref.~\cite{Catani:2002hc}.
\end{itemize}
The first algorithm is also used in the nested soft-collinear subtraction
scheme~\cite{Caola:2017dug,Devoto:2025kin,Devoto:2025jql}.
We assign gluon emissions to a certain quark radiator based on an angular
partitioning that respects collinear safety at high virtualities:
\begin{equation}\label{eq:sectors}
  \frac{\alpha_s}{2\pi}\,\mathcal{K}_R^{(e)}=\int{\rm d}\Phi_{+1}^{(e)}\;
  \omega_e\,\frac{\sum|\mathcal{M}_4|^2}{\sum|\mathcal{M}_3|^2}\;.
\end{equation}
The sector weights are given by
\begin{equation}\label{eq:sector_weights}
  \omega_q=\frac{(p_1p_3)(p_2n)}{(p_1p_3)(p_2n)+(p_1p_2)(p_3n)}\;,
  \qquad
  \omega_{\bar{q}}=1-\omega_q\;,
\end{equation}
such that $\mathcal{K}_R=\mathcal{K}_R^{(q)}+\mathcal{K}_R^{(\bar{q})}$.
Ultraviolet and infrared singularities are regularized in dimensional regularization.
The coupling renormalization is performed in the $\MSbar$ scheme with $n_l$
light flavors and one heavy flavor, and the heavy quark masses are renormalized on shell.
Due to the dead cone effect~\cite{Dokshitzer:1991fd}, there are no double poles,
and all singularities are associated with soft-gluon effects.

The diagrams not shown in Fig.~\ref{fig:virtual-corrections} are the vacuum polarization
and self-energy diagrams, as well as those which factorize into the virtual correction
of the hard process times a leading-order splitting function (see also
Fig.~\ref{fig:factorizable-virtuals}). As long as the momentum $q$ is not soft,
these corrections give an infrared finite but numerically large contribution
to the total $K$-factor. It makes the NLO result dependent on the hard scale $n^2$ via a
double logarithm of the form $\ln^2(\tilde{p}_{23}^2/n^2)$, where $\tilde{p}_{23}$
depends on the final-state momenta through the mapping to the underlying Born kinematics.
In order to remove this contribution, we set the photon energy to zero at fixed photon direction. 

When computing the higher-order correction to the splitting function, one must subtract
the effects that have to be attributed to different evolution histories. The only such
correction to the $g\to Q\bar{Q}$ splitting with heavy quarks stems from an evolution
history where the splitting follows the emission of a hard gluon.
Applied to the case of our Stueckelberg construction, it defines the subtraction term
$\mathcal{K}_g$, which is computed in App.~\ref{sec:Kg}. The effective $K$-factor
of the $g\to Q\bar{Q}$ splitting is finally given by
\begin{equation}\label{eq:Ksplit}
  \mathcal{K}_{g\to Q\bar{Q}}=\mathcal{K}_V^{(0)}+\mathcal{K}_R^{(0)}-\mathcal{K}_g^{(0)}\;,
\end{equation}
where the superscripts $^{(0)}$ refer to the limit of vanishing photon energy,
$q^\mu\to\lambda q^\mu$, $\lambda\to 0$. Note that we obtain this result
by directly setting the energy to zero at fixed direction, i.e. no actual
limiting procedure is involved.

\subsection{Structure of the virtual corrections}
\label{sec:virt}
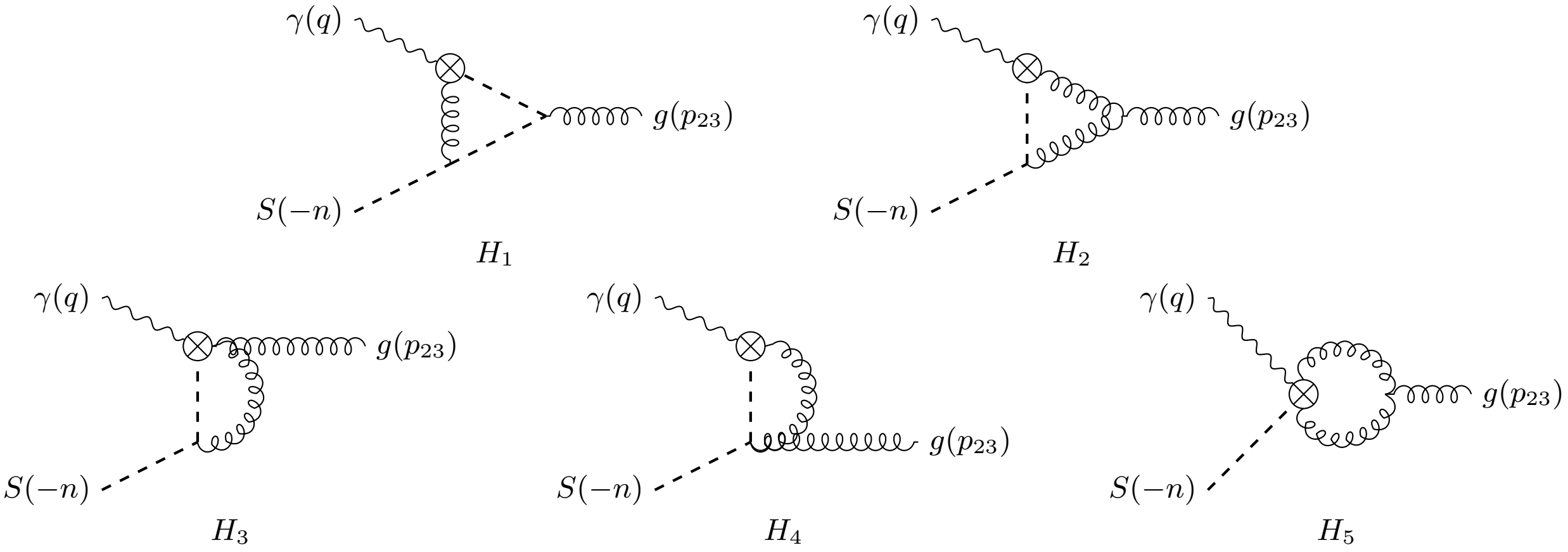
\begin{figure}[t]
\begin{tabular}{@{}c@{}}
\begin{tabular}{@{}c@{\hspace{8mm}}c@{}}
\begin{tikzpicture}[baseline={(0,0)}]
  \begin{feynman}
    \vertex[label=left:{$S(-n)$}]         (s)  at (-2, -1);
    \vertex                               (e1) at (-1, -0.5);
    \vertex                               (e2) at (0, 0);
    \vertex[crossed dot, minimum size=3mm] (h) at (-1, 0.5) {};
    \vertex[label=right:{$g(p_{23})$}]    (g)  at (1, 0);
    \vertex[label=left:{$\gamma(q)$}]    (a)  at (-2, 1);
    \diagram* {
      (s)  -- [scalar, thick] (e1) -- [scalar, thick] (e2) -- [scalar, thick] (h),
      (h)  -- [gluon] (e1),
      (g)  -- [gluon]         (e2),
      (h)  -- [photon]        (a),
    };
  \end{feynman}
\end{tikzpicture} &
\begin{tikzpicture}[baseline={(0,0)}]
  \begin{feynman}
    \vertex[label=left:{$S(-n)$}]         (s)  at (-2, -1);
    \vertex                               (e) at (-1, -0.5);
    \vertex                               (t) at (0, 0);
    \vertex[crossed dot, minimum size=3mm] (h) at (-1, 0.5) {};
    \vertex[label=right:{$g(p_{23})$}]    (g)  at (1, 0);
    \vertex[label=left:{$\gamma(q)$}]    (a)  at (-2, 1);
    \diagram* {
      (s)  -- [scalar, thick] (e) -- [scalar, thick] (h),
      (e)  -- [gluon]         (t),
      (t)  -- [gluon]         (h),
      (g)  -- [gluon]         (t),
      (h)  -- [photon]        (a),
    };
  \end{feynman}
\end{tikzpicture} \\
$H_1$ & $H_2$
\end{tabular}\\[6mm]
\begin{tabular}{@{}c@{\hspace{8mm}}c@{\hspace{8mm}}c@{}}
\begin{tikzpicture}[baseline={(0,0)}]
  \begin{feynman}
    \vertex[label=left:{$S(-n)$}]         (s)  at (-2, -1);
    \vertex                               (e) at (-1, -0.5);
    \vertex[crossed dot, minimum size=3mm] (h) at (-1, 0.5) {};
    \vertex[label=right:{$g(p_{23})$}]    (g)  at (.75, 0.5);
    \vertex[label=left:{$\gamma(q)$}]    (a)  at (-2, 1);
    \diagram* {
      (s)  -- [scalar, thick] (e) -- [scalar, thick] (h),
      (e)  -- [gluon, half right,looseness=1.75] (h),
      (g)  -- [gluon]         (h),
      (h)  -- [photon]        (a),
    };
  \end{feynman}
\end{tikzpicture} &
\begin{tikzpicture}[baseline={(0,0)}]
  \begin{feynman}
    \vertex[label=left:{$S(-n)$}]         (s)  at (-2, -1);
    \vertex                               (e) at (-1, -0.5);
    \vertex[crossed dot, minimum size=3mm] (h) at (-1, 0.5) {};
    \vertex[label=right:{$g(p_{23})$}]    (g)  at (.75, -0.5);
    \vertex[label=left:{$\gamma(q)$}]    (a)  at (-2, 1);
    \diagram* {
      (s)  -- [scalar, thick] (e) -- [scalar, thick] (h),
      (e)  -- [gluon, half right,looseness=1.75] (h),
      (e)  -- [gluon]         (g),
      (h)  -- [photon]        (a),
    };
  \end{feynman}
\end{tikzpicture} &
\begin{tikzpicture}[baseline={(0,0)}]
  \begin{feynman}
    \vertex[label=left:{$S(-n)$}]         (s)  at (-2, -1);
    \vertex                               (t) at (-0.15, 0);
    \vertex[crossed dot, minimum size=3mm] (h) at (-1, 0) {};
    \vertex[label=right:{$g(p_{23})$}]    (g)  at (0.75, 0);
    \vertex[label=left:{$\gamma(q)$}]    (a)  at (-2, 1);
    \diagram* {
      (s)  -- [scalar, thick] (h),
      (h)  -- [gluon, half right,looseness=1.5]  (t),
      (t)  -- [gluon, half right,looseness=1.5]  (h),
      (g)  -- [gluon]         (t),
      (h)  -- [photon]        (a),
    };
  \end{feynman}
\end{tikzpicture}\\
$H_3$ & $H_4$ & $H_5$
\end{tabular}\\[6mm]
\end{tabular}
\caption{Virtual corrections to the $S\to \gamma Q\bar{Q}$ process that factorize into
  a correction to the hard process and the leading-order splitting tensor. A $g\to Q\bar{Q}$
  splitting attached to the external gluon is understood. Diagram $H_4$ vanishes, and for
  onshell gluons, $p_{23}^2=0$, diagram $H_5$ vanishes as well.}
\label{fig:factorizable-virtuals}
\end{figure}

In order to simplify the one-loop integrals, we work in the Background Field Method
using Feynman gauge for the quantum gluons, and including ghosts (see also Eq.~\eqref{eq:LGF_BFM}).
We have checked that the results are identical in a general covariant gauge.
The virtual correction is the sum of the diagrams of Figs.~\ref{fig:virtual-corrections}
and~\ref{fig:factorizable-virtuals}, the self-energy of the gluon (labeled ${\cal K}_\Pi$)
and the UV counterterms (labeled ${\cal K}_{\rm ct}$),
\begin{equation}\label{eq:Kvirt_parts}
  \mathcal{K}_V=(V_a+V_b+B_q+B_{\bar{q}}+C)
  +\mathcal{K}_H+\mathcal{K}_\Pi+\mathcal{K}_{\rm ct}\;.
\end{equation}
The real part of the interference with the Born matrix element is understood.
We define $s_{23}=p_{23}^2$ and $\beta^2=1-4\mu_Q^2$.
The vertex diagrams $V_a$ and $V_b$ contribute corrections to the general form of the
quark-gluon vertex, $\Gamma^\mu=F_1\gamma^\mu+F_2\,i\sigma^{\mu\nu}p_{23,\nu}/(2m)$.
They can be expressed in terms of the electric and magnetic form factors,
$G_E=F_1+F_2/(1-\beta^2)$ and $G_M=F_1+F_2$~\cite{Rosenbluth:1950yq}, as
\begin{equation}\label{eq:Vab}
  V_a=(2C_F-C_A)\Big[w\,G_E^{(a)}+(1-w)\,G_M^{(a)}\Big]\;,\qquad
  V_b=2C_A\Big[w\,G_E^{(b)}+(1-w)\,G_M^{(b)}\Big]\;,
\end{equation}
where $w=4\mu_Q^2\sin^2\theta/(1+\cos^2\theta+4\mu_Q^2\sin^2\theta)$, using the
decay angle defined in Eq.~\eqref{eq:pgq_lo_angle}. The abelian vertex
gives~\cite{Bernreuther:2004ih}
\begin{equation}\label{eq:F1a}
  \begin{split}
  G_M^{(a)}=&\;\bigg(\frac12+\frac{1+\beta^2}{2\beta}L\bigg)\bigg(\frac1\eps+\ln\frac{\mu^2}{m^2}\bigg)+\frac{3\beta}{2}L
  +\frac{1+\beta^2}{2\beta}\bigg(\pi^2-\frac{L^2}{2}-2\Li\frac{2\beta}{1+\beta}\bigg)\;,
  \qquad
  G_E^{(a)}=G_M^{(a)}-\beta\frac{L}{2}\;,
  \end{split}
\end{equation}
where $L=\ln((1+\beta)/(1-\beta))$. The non-abelian vertex gives
\begin{equation}\label{eq:F1b_BFM}
  \begin{split}
  G_M^{(b)}=&\;\frac14\bigg(\frac1\eps+\ln\frac{\mu^2}{m^2}\bigg)+\frac{1}{2}+\frac{1-4\beta^2}{4\beta^2}\ln\mu_Q^2+\frac{1-\beta^2}{8\beta^2}\,c_b\;,\\
  G_E^{(b)}=&\;\frac14\bigg(\frac1\eps+\ln\frac{\mu^2}{m^2}\bigg)-\frac{1+\beta^2}{2\beta^2}\ln\mu_Q^2-\frac{1-\beta^2}{4\beta^2}\,c_b\;,
  \end{split}
\end{equation}
where $c_b$ stems from the scalar triangle integral with two gluon propagators and is defined as
\begin{equation}\label{eq:cb}
  c_b=\frac1\beta\bigg[\frac{\pi^2}{6}+\frac{L^2}{2}+2\Li\bigg(\!-\frac{1-\beta}{1+\beta}\bigg)\bigg]\;.
\end{equation}
The results for the box diagrams are more involved. However, we only need the expressions
for vanishing photon energy at fixed photon direction. In this case the box reduces
to a difference of two three-point functions. Defining $B_q^{(0)}=B_q|_{\lambda=0}$,
we find
\begin{equation}\label{eq:softbox}
  \frac{B_q^{(0)}+B_{\bar{q}}^{(0)}}{C_A}=
  \frac{L}{\beta}\,\Big[\frac{1}{\eps}
  +\ln\frac{\mu^2}{m\sqrt{n^2}}\Big]
  +2\,T(\beta)+\frac{\rho(\beta)}{1-2(z(1-z)-\mu_Q^2)}\;,
\end{equation}
where
\begin{equation}\label{eq:softbox_coefficients}
  \begin{split}
      T=&\;\frac{7\beta^2-3}{8\beta^5}\,\Big[\Li\frac{1+\beta}{2}+\frac{1}{8}\ln^2\mu_Q^2\Big]+\frac{3\,(4\beta^4+\beta^2-1)}{8\beta^5}\,\Li\Big(\!-\frac{1-\beta}{1+\beta}\Big)-\frac{1}{\beta}\,\Li\frac{2\beta}{1+\beta}+\frac{8\beta^4-\beta^2-3}{64\beta^5}\,L^2\\
        &+\frac{8\beta^4-7\beta^2+3}{16\beta^5}\,\frac{L}{2}\ln\mu_Q^2-\frac{2\beta^2-1}{2\beta\,(1-\beta^2)}\,L-\frac{6\beta^4-7\beta^2+3}{4\beta^4\,(1-\beta^2)}\ln\mu_Q^2+\frac{6\beta^3-12\beta+\pi^2(3\beta^2-1)}{24\beta^3}\;,\\
      \rho=&\;\frac{1-\beta^2}{8\beta^5}\,\bigg\{(4\beta^4-11\beta^2+3)\Big[\Li\frac{1+\beta}{2}-\frac{L}{4}\ln\mu_Q^2+\frac{1}{8}\ln^2\mu_Q^2\Big]-\frac{3\,(4\beta^4-3\beta^2-5)}{8}\,L^2\\
        &-(4\beta^4+\beta^2-9)\,\Li\Big(\!-\frac{1-\beta}{1+\beta}\Big)+8\beta^3-\frac{\pi^2\,(4\beta^4-5\beta^2-3)}{6}\bigg\}
        -\frac{L}{\beta}-\frac{5\beta^2-3}{2\beta^4}\ln\mu_Q^2\;.
  \end{split}
\end{equation}
The seagull term is finite and has the same structure as the vertex corrections,
\begin{equation}\label{eq:Ctri}
  C=C_A\bigg[(1-w)\ln\mu_Q^2-\frac{w}{2}\,c_b\bigg]\;.
\end{equation}
The self-energies of the gluon, with loops of the gluon and the ghost,
of the $n_l$ massless quarks and of the heavy quark, give
\begin{equation}\label{eq:KPi_BFM}
  \begin{split}
  \mathcal{K}_\Pi=&\;\beta_0(n_l+1)\bigg(\frac1\eps
  +\ln\frac{\mu^2}{s_{23}}\bigg)+2\Gamma^{(2)}_{\rm cusp}(n_l+1)+\frac{\pi^2}{3}C_A
  -\frac43T_R\,\Delta_Q(\mu_Q)\;,
  \end{split}
\end{equation}
where
\begin{equation}
  \beta_0(n_f)=\frac{11}{3}C_A-\frac{4}{3}T_Rn_f\;,
  \qquad
  \Gamma^{(2)}_{\rm cusp}(n_f)=\bigg(\frac{67}{18}-\frac{\pi^2}{6}\bigg)C_A
    -\frac{10}{9}T_Rn_f\;,
\end{equation}
and where $\Delta_Q=-\ln\mu_Q^2+4\mu_Q^2-\big(1+2\mu_Q^2\big)\beta L$
is a threshold function accounting for the mass of the heavy quark.
The diagrams $H_1$ through $H_5$ of Fig.~\ref{fig:factorizable-virtuals}
are one-loop corrections to the production of the off-shell gluon.
Again, we only need their results for vanishing photon energy.
Due to the structure of the diagrams, no limit has to be taken. Defining
$\mathcal{K}_H^{(0)}=\mathcal{K}_H|_{\lambda=0}$, we find
\begin{equation}\label{eq:softKH}
  \mathcal{K}_H^{(0)}=
  C_A\,\bigg[-\frac{1}{\eps}-\ln\frac{\mu^2}{n^2}+\frac{1}{6}-\frac{\pi}{\sqrt{3}}\bigg]\;.
\end{equation}
The coupling $c$ of Eq.~\eqref{eq:LStueckelberg} renormalizes like the strong coupling,
$\delta Z_c=\delta Z_g$. The on-shell wave-function constant of the scalar vanishes,
because its ultraviolet and infrared poles cancel. The counterterms are then
$\mathcal{K}_{\rm ct}=-C_F(3/\eps+3\ln(\mu^2/m^2)+4)-\beta_0/\eps$, where $\beta_0=\beta_0(n_l+1)$.
The sum of all virtual corrections and counterterms for vanishing photon energy is
\begin{equation}\label{eq:softvirtcomb}
  \begin{split}
    \mathcal{K}_V^{(0)}=&\;\bigg(\frac{1}{\eps}+\ln\frac{\mu^2}{n^2}\bigg)
    \bigg[C_F\bigg(\frac{1+\beta^2}{\beta}\,L-2\bigg)
    +C_A\bigg(\frac{1-\beta^2}{2\beta}\,L-1\bigg)\bigg]
    +\beta_0\ln\frac{\mu^2}{n^2}+C_F\,f_F+C_A\,f_A+T_R\,f_T\;.
  \end{split}
\end{equation}
The coefficients of the individual color structures are
\begin{align}\label{eq:softvirtcomb_coefficients}\nonumber
    f_F=&\;\frac{1+\beta^2}{\beta}\,\bigg(\pi^2-\frac{L^2}{2}-L\,\ln\mu_Q^2-2\,\Li\frac{2\beta}{1+\beta}\bigg)+\frac{1+2\beta^2}{\beta}\,L
    +2\ln\mu_Q^2-4-\frac{1-\beta^2}{\beta}\,\frac{L}{1-2(z(1-z)-\mu_Q^2)}\;,\\\nonumber
    f_A=&\;-\frac{1+\beta^2}{2\beta}\,\bigg(\pi^2-\frac{L^2}{2}-L\,\ln\mu_Q^2-2\,\Li\frac{2\beta}{1+\beta}\bigg)-\frac{1}{2\beta}\Big[L^2+4\,\Li\frac{2\beta}{1+\beta}\Big]
    +\frac{1+3\beta^2}{2\beta^2}\,c_b+\frac{73}{9}-\frac{\pi}{\sqrt{3}}\\\nonumber
    &\;+\frac{1-5\beta^2+2\beta^4}{2\beta\,(1-\beta^2)}\,L+\frac{1-3\beta^2+\beta^4}{\beta^2(1-\beta^2)}\,\ln\mu_Q^2
    -\frac{1}{1-2(z(1-z)-\mu_Q^2)}\,\Big[\frac{\ln\mu_Q^2}{\beta^2}+\frac{1+\beta^2}{2\beta}\,L+\frac{1-\beta^2}{2\beta^2}\,c_b\Big]\;,\\
    f_T=&\;-\frac{4}{3}\Big[-\ln\mu_Q^2+1-\beta^2-\frac{(3-\beta^2)\,\beta L}{2}\Big]-\frac{20}{9}\,(n_l+1)\;.
\end{align}

\subsection{Structure of the real corrections}
\label{sec:reals}
The Feynman diagrams that contribute to the real-emission corrections
are shown in Fig.~\ref{fig:real-emission}. If they are computed in the
linear gauge of Eq.~\eqref{eq:dbarGY}, diagrams
${\cal M}_b$ and ${\cal M}_d$ vanish and the calculation becomes an
extension of Ref.~\cite{Hoche:2025vto}. Our results are written in the
notation of this reference, using the scalar invariants $\st_{ij}=2p_ip_j$,
$s_{23}=\st_{23}+2m^2$, $\st_{123}=\st_{12}+\st_{13}+\st_{23}$,
$s_{123}=\st_{123}+2m^2$, and the light-cone momentum fractions
$z_k=(p_kq)/(p_{123}q)$.
The integrand of ${\cal K}_R$ in Eq.~\eqref{eq:Kdef} can be separated
into an abelian and a non-abelian component:
\begin{equation}\label{eq:M4}
  \begin{split}
    \frac{\sum|\mathcal{M}_4|^2}{\sum|\mathcal{M}_3|^2}=&\;8\pi\alpha_s\mu^{2\eps}\,
    \frac{\hat{s}_{23}}{s_{123}^2}\,
    \frac{\avg{P^{\rm(ab)}_{g\to gQ\bar{Q}}(z_2,z_3)}
    +\avg{P^{\rm(nab)}_{g\to gQ\bar{Q}}(z_2,z_3)}_{\rm S}}{\avg{P_{gQ}(\hat{z}_2)}}\;.
  \end{split}
\end{equation}
The abelian part is given by the spin average of Eq.~(27) of
Ref.~\cite{Hoche:2025vto}:
\begin{equation}\label{eq:Pab_perp}
  \begin{split}
  \frac{\avg{P^{\rm(ab)}_{g\to gQ\bar{Q}}}}{C_FT_R}=&\;
  2s_{123}\bigg(\frac{\st_{23}}{\st_{12}\st_{13}}-\frac{m^2}{\st_{12}^2}-\frac{m^2}{\st_{13}^2}\bigg)
  +(1-\eps)\bigg(\frac{\st_{12}}{\st_{13}}+\frac{\st_{13}}{\st_{12}}\bigg)-2\eps\\
  &-\frac{4}{1-\eps}\bigg[\frac{\st_{123}}{\st_{12}\st_{13}}\,\tilde{p}_{2,13}\tilde{p}_{3,12}
  +m^2\bigg(\frac{\tilde{p}_{2,13}^2}{\st_{13}^2}+\frac{\tilde{p}_{3,12}^2}{\st_{12}^2}\bigg)\bigg]
  +\frac{2s_{123}}{\st_{12}\st_{13}}\,\tilde{p}_{1,23}^2\;,
  \end{split}
\end{equation}
where $\tilde{p}_{1,23}^\mu=-d^{\mu\nu}(p_{123},q)\,p_{1,\nu}$ etc.\ are
the projections of the individual momenta onto the space transverse to
$p_{123}$ and $q$. For $m=0$, Eq.~\eqref{eq:Pab_perp} reduces to Eq.~(68)
of Ref.~\cite{Catani:1999ss}.
The non-abelian real-emission corrections in
$\avg{P^{\rm(nab)}_{g\to gQ\bar{Q}}}_{\rm S}$
are slightly more involved. They are given by the spin average
of Eq.~(28) of Ref.~\cite{Hoche:2025vto} and a correction term
associated with the production vertex:
\begin{equation}\label{eq:PnabS}
  \avg{P^{\rm(nab)}_{g\to gQ\bar{Q}}}_{\rm S}=
  \avg{P^{\rm(nab)}_{g\to gQ\bar{Q}}}+{\cal P}^{\rm(nab)}\;.
\end{equation}
The first term is defined as
\begin{equation}\label{eq:Pnab}
  \begin{split}
  &\;\frac{\avg{P^{\rm(nab)}_{g\to gQ\bar{Q}}}}{C_AT_R}=
  -\frac{1}{2}\,\frac{\avg{P^{\rm(ab)}_{g\to gQ\bar{Q}}}}{C_FT_R}
  +\frac{1}{4}\bigg\{-\frac{t_{23,1}^2}{s_{23}^2}
  +\frac{8\st_{123}(1-z_1)}{(1-\eps)\,z_1s_{23}^2}\,\tilde{p}_{2,3}^2
  +\frac{2s_{123}}{s_{23}}\frac{1-z_1+2z_1^2}{z_1(1-z_1)}\\
  &\qquad-\frac{8m^2}{1-\eps}\bigg[\frac{\tilde{p}_{2,3}^2}{z_1}\bigg(\frac{z_1}{\st_{12}^2}-\frac{2(1-z_1)}{s_{23}^2}\bigg)
  -\frac{2\,\tilde{p}_{1,23}\tilde{p}_{2,3}}{1-z_1}\bigg(\frac{z_2}{\st_{13}^2}+\frac{1-z_1}{\st_{13}s_{23}}\bigg)
  +\frac{\tilde{p}_{1,23}^2}{(1-z_1)^2}\bigg(\frac{z_2}{\st_{13}}+\frac{1-z_1}{s_{23}}\bigg)^{\!2}\,\bigg]\\
  &\qquad
  +\frac{s_{123}}{\st_{12}s_{23}}\bigg[\frac{2s_{123}\,z_2(1-2z_1)}{z_1(1-z_1)}
  +\frac{8z_2^2\,\tilde{p}_{3,12}^2}{(1-\eps)\,z_1(1-z_1)}-4\,\tilde{p}_{2,13}^2
  -\frac{4\,\tilde{p}_{2,13}\tilde{p}_{3,12}}{1-\eps}\bigg(\frac{2z_2(z_3-z_1)}{z_1(1-z_1)}+1-\eps\bigg)\bigg]\\
  &\qquad+\frac{2\st_{13}}{\st_{12}}(1-\eps)
  +\frac{2\st_{123}}{\st_{12}}\bigg(\frac{1-z_3}{z_1(1-z_1)}-2\bigg)
  -1-\frac{4m^2s_{123}}{\st_{13}^2}-\frac{4m^2}{\st_{13}}\bigg(2-\frac{1-z_2}{z_1(1-z_1)}\bigg)
  +(2\leftrightarrow3)\bigg\}\;,
  \end{split}
\end{equation}
where $\tilde{p}_{2,3}=(z_3p_2-z_2p_3)/(z_2+z_3)$, and
\begin{equation}\label{eq:def_tijk}
  t_{ij,k}=2\,\frac{z_i\st_{jk}-z_j\st_{ik}}{z_i+z_j}+\frac{z_i-z_j}{z_i+z_j}\,s_{ij}\;.
\end{equation}
For $m=0$, it reduces to Eq.~(69) of Ref.~\cite{Catani:1999ss}.
The correction to the production vertex, ${\cal P}^{\rm(nab)}$,
vanishes in the triple quasi-collinear limit, $s_{123}\to\lambda s_{123}$,
$m^2\to\lambda m^2$, with $\lambda\to 0$.
It is listed in App.~\ref{sec:real_nab_production}.

\subsection{Inclusive NLO correction}
\label{sec:integration_real}
In this section we present a computation of the inclusive NLO correction,
for which an integration over the real-emission phase space must be performed.
A summary of kinematics mappings and phase space factorization for this purpose
is given in App.~\ref{sec:phase_space}. It is important to preserve
the invariant mass of the decaying gluon, which is achieved by attributing
the recoil in the parton recombination to the entire $gQ\bar{Q}$ system.
The only difference between the radiation and splitting parametrization
in App.~\ref{sec:phase_space} is then how the real-emission terms map onto
the Born in terms of the quark decay angle, which in turn is measured
in terms of the splitting variable, $z$. For simplicity, we will only report
results that are averaged over $z$. A fully differential computation is
possible using the techniques presented here, but is not needed for
phenomenology until embedded into analytic resummation or a numerical
evolution algorithm.

We define the Born variables as $\hat{s}_{23}$ and $\hat{z}$. The integral
of the Born rate times a correction over $\hat{z}$ at fixed $\hat{s}_{23}$
will be defined as
\begin{equation}\label{eq:krravg}
  \avg{f}_z=\frac{1}{N_z}\int_{(1-\beta)/2}^{(1+\beta)/2}{\rm d}\hat z\;\Big[1-2(\hat{z}(1-\hat{z})-\mu_Q^2)\Big]\,f(\hat z)\;,
\end{equation}
where the normalization is given by
\begin{equation}\label{eq:krravg_norm}
  N_z=\int_{(1-\beta)/2}^{(1+\beta)/2}{\rm d}\hat{z}\,\Big[1-2(\hat{z}(1-\hat{z})-\mu_Q^2)\Big]
  =\frac{\beta\,(3-\beta^2)}{3}\;.
\end{equation}
Due to momentum conservation, $\avg{\mathcal{K}_R}_z$ is the same in
radiation and splitting kinematics.

Using the above definition, the integral of the abelian real corrections,
combined with the abelian part of the virtual corrections, both taken at vanishing photon energy,
is the K{\"a}ll{\'e}n-Sabry result for the fourth order vacuum polarization~\cite{Kallen:1955fb,
  Jersak:1981sp,Schwinger:1989ka,Chetyrkin:1996cf,Kiyo:2009gb}
\begin{equation}\label{eq:krrab}
  \begin{split}
    \avg{\mathcal{K}_V^{\rm(0)ab}+\mathcal{K}_R^{\rm(0)ab}}_z
    =&\;2C_F\,2\bigg\{\frac{1+\beta^2}{2\beta}\bigg[
    4\Li\Big(\frac{1-\beta}{1+\beta}\Big)+2\Li\Big(\!-\frac{1-\beta}{1+\beta}\Big)
    +\ln\frac{1-\beta}{1+\beta}\,\bigg(2\ln\frac{2\beta}{1+\beta}+\ln\frac{2}{1+\beta}\bigg)\bigg]\\
    &-2\ln\frac{2\beta}{1+\beta}-\ln\frac{2}{1+\beta}
    -\frac{(1-\beta)(33-39\beta-17\beta^2+7\beta^3)}{16\beta\,(3-\beta^2)}\,
    \ln\frac{1-\beta}{1+\beta}+\frac{3\,(5-3\beta^2)}{8\,(3-\beta^2)}\bigg\}\;.
  \end{split}
\end{equation}
For small velocities, this expression approaches $C_F(\pi^2/\beta-8)$,
which makes the Coulomb singularity manifest. Note that Eq.~\eqref{eq:krrab}
is independent of the renormalization scale.

The integral of the non-abelian real corrections, combined with the
non-abelian part of the virtual corrections and the $g\to gg[g\to Q\bar{Q}]$
counterterm from App.~\ref{sec:Kg}, all taken at vanishing photon energy,
gives
\begin{equation}\label{eq:krrnabcombg}
  \avg{\mathcal{K}_V^{\rm(0)nab}+\mathcal{K}_R^{\rm(0)nab}-\mathcal{K}_g^{\rm(0)}}_z
  =\beta_0\ln\frac{\mu^2}{n^2}+C_A\,f_A^{g}(\beta)+T_R\,f_T\;,
\end{equation}
where
\begin{equation}\label{eq:krrnabcombg_coefficients}
  \begin{split}
    f_A^{g}=&\;\frac{4\,(1-\beta^2)}{\beta}\,\bigg[\Li\Big(\frac{1-\beta}{1+\beta}\Big)
    -\frac{L}{2}\ln\frac{2\beta}{1+\beta}\bigg]
    +\frac{15-9\beta^2+2\beta^4}{\beta\,(3-\beta^2)}\,\Li\Big(-\frac{1-\beta}{1+\beta}\Big)\\
    &-\frac{7-4\beta^2+\beta^4}{\beta\,(3-\beta^2)}\,L\,\ln\frac{2}{1+\beta}
    +\frac{1-\beta^2}{4\beta\,(3-\beta^2)}\,L^2-\frac{\pi^2\,(27-11\beta^2)}{12\beta\,(3-\beta^2)}
    +\frac{(1-\beta)^2\,q_7(\beta)}{384\,\beta\,(1+\beta)(3-\beta^2)}\,L\\
    &+\frac{2\,(7-6\beta^2+\beta^4)}{(1-\beta^2)(3-\beta^2)}\,\ln\frac{2}{1+\beta}-4\ln\frac{2\beta}{1+\beta}
    +\frac{7739-2879\beta^2-67\beta^4-9\beta^6}{192\,(3-\beta^2)}-\frac{\pi}{\sqrt{3}}\;,
  \end{split}
\end{equation}
and where $q_7(\beta)=389+1551\beta+1345\beta^2+539\beta^3+255\beta^4+109\beta^5+27\beta^6+9\beta^7$.

In the limit $m^2\ll n^2$, the sum of abelian and non-abelian corrections is 
\begin{equation}\label{eq:krrnabasym}
  \avg{\mathcal{K}_V^{(0)}+\mathcal{K}_R^{(0)}-\mathcal{K}_g^{(0)}}_z
  \overset{m^2\ll n^2}{\longrightarrow}
  \frac{3C_F}{2}+C_A\bigg(\frac{311}{24}-\frac{\pi}{\sqrt{3}}
  -\frac{2\pi^2}{3}\bigg)-\frac{20}{9}\,T_R(n_l+1)+\beta_0\ln\frac{\mu^2}{n^2}\;.
\end{equation} 
The part $C_A(1/6-\pi/\sqrt{3})$ of this constant stems from the one-loop correction
to the production vertex, Eq.~\eqref{eq:softKH}. In the light quark case, the equivalent
of Eq.~\eqref{eq:softKH} at zero gluon virtuality can be removed from the virtual corrections,
which leaves the collinearly factorized one-loop splitting function for $g\to q\bar{q}$.
We have checked that this reproduces the results of Refs.~\cite{Kosower:1999rx,Bern:1999ry},
both for $g\to q\bar{q}$ and for $g\to gg$.
In the heavy quark case there is no equivalent of this separation
into production and decay, because the finite quark masses prevent
the gluon virtuality from reaching zero, and the factorization is not possible.
Removing any finite part of the correction to the production vertex instead
would correspond to a scheme choice, which can only be made upon embedding our
results into a specific resummation method.
At $\mu^2=n^2$, the result in Eq.~\eqref{eq:krrnabasym} is approached rapidly
by the sum of Eqs.~\eqref{eq:krrab} and~\eqref{eq:krrnabcombg}. The correction
is at most 1\% for $n^2\ge10m^2$. For $n^2<5m^2$, the Coulomb term becomes relevant.
We investigate its behavior in more detail in the following.

\subsection{Sommerfeld suppression at small heavy-quark velocity}
\label{sec:sommerfeld}
Near threshold the abelian vertex $V_a$ of Fig.~\ref{fig:virtual-corrections} gives
the Coulomb term, $2G_M^{(a)}\to\pi^2/\beta$, so that $V_a\to-\pi^2/(6\beta)$. This
result can be systematically resummed into a Sommerfeld correction~\cite{Sommerfeld:1931qaf}
for a repulsive potential. The Taylor coefficients of the resummed formula correspond
to ladder diagrams where each rung gives a factor $\alpha_s/\beta$. The leading term
is obtained by matching the result for $V_a$ to the generic expressions in
Ref.~\cite{Beneke:2011mq}. As in the previous subsection, we set the photon energy
to zero at fixed photon direction. This gives
\begin{equation}\label{eq:coulomb_res}
  P_{gQ}^{\rm res}(z,\mu_Q)=\mathcal{S}(\beta)\,P_{gQ}(z,\mu_Q)
  \bigg[1+\frac{\alpha_s(\mu)}{2\pi}
  \bigg(\mathcal{K}_V^{(0)}+\mathcal{K}_R^{(0)}-\mathcal{K}_g^{(0)}
  +\frac{\pi^2}{6\beta}\bigg)\bigg]\;,
\end{equation}
where
\begin{equation}\label{eq:sommerfeld_factor}
  \mathcal{S}(\beta)=\frac{X}{e^X-1}\;,
  \qquad\text{and}\qquad
  X=\frac{\pi\alpha_s(\mu_C)}{6\beta}\;.
\end{equation}
In the Sommerfeld factor the strong coupling is evaluated at the Coulomb scale
$\mu_C^2=(2m\beta\gamma)^2+(C_Fm\,\alpha_s(\mu_C))^2$, where $\gamma=1/\sqrt{1-\beta^2}$.
This is a smooth variant of the scale in Refs.~\cite{Beneke:2010da,Beneke:2011mq},
with the same behavior near threshold. In the matching term of Eq.~\eqref{eq:coulomb_res}
the renormalization scale $\mu$ is used.
For most practical applications near threshold, it will be sufficient to replace the
NLO correction $\mathcal{K}_V^{(0)}+\mathcal{K}_R^{(0)}-\mathcal{K}_g^{(0)}$
in Eq.~\eqref{eq:coulomb_res} by its $z$-averaged form in Eqs.~\eqref{eq:krrab}
and~\eqref{eq:krrnabcombg}. We investigate the numerical effect of this approximation
in Sec.~\ref{sec:pheno}.

\section{Validation and phenomenology}
\label{sec:pheno}
\begin{figure}[t]
  \centering
  \includegraphics[width=\textwidth]{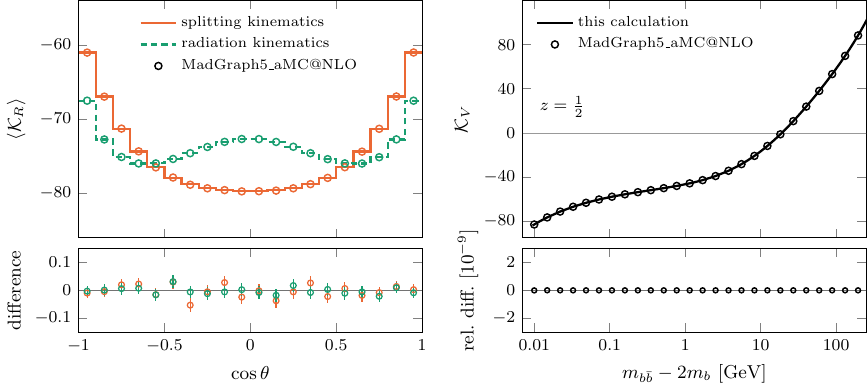}
  \caption{Real-emission and virtual corrections for bottom quarks at
    $\sqrt{n^2}=300$~GeV, for non-zero photon energy. See the main text for details.}
  \label{fig:check}
\end{figure}
We validate our calculation by comparing with an implementation of the
Stueckelberg-inspired model in MadGraph5\_aMC@NLO~\cite{Alwall:2014hca},
using the UFO standard~\cite{Degrande:2011ua,Darme:2023jdn} with the
Feynman rules generated by FeynRules~\cite{Christensen:2008py,Alloul:2013bka}.
The form factor of the hard vertex is not part of the UFO model and is applied
to every event at the analysis stage.
Figure~\ref{fig:check} compares real-emission and virtual corrections
for bottom quarks with $m_b=4.75$~GeV at $\sqrt{n^2}=300$~GeV, for non-zero photon energy.
Lines show our calculation and symbols show the results from
MadGraph5\_aMC@NLO. The left panel compares
the real-emission correction $\mathcal{K}_R$ averaged over bins
of the decay angle $\theta$ in Eq.~\eqref{eq:pgq_lo_angle}, integrated over the
invariant mass of the $b\bar{b}$ pair, with the scale fixed at
$\mu=\sqrt{n^2}$. The integral in Eq.~\eqref{eq:Kdef} has a soft pole
in dimensional regularization. In our comparison, MadGraph5\_aMC@NLO
computes $S\to\gamma b\bar{b}g$ using Frixione-Kunszt-Signer
subtraction~\cite{Frixione:1995ms,Frederix:2009yq}, adds back the integrated
subtraction terms but leaves out the virtual correction,
which gives the finite part of $\mathcal{K}_R$.
The analysis maps each event onto a Born configuration with the same kinematics
and sector weights as our calculation, either the splitting kinematics with the
spectator $p_3$ (orange) or the radiation kinematics, in which the scalar
and the photon take the recoil (aqua).
Both kinematics preserve the virtuality of the gluon. They give the same
distribution in the invariant mass of the pair and differ only in how the
real-emission configurations map onto the decay angle.
The right panel shows the virtual correction $\mathcal{K}_V$ at $z=1/2$ with
$\mu^2=\hat{s}_{23}$, as a function of the mass of the pair measured from
the threshold, $m_{b\bar{b}}-2m_b$. MadGraph5\_aMC@NLO evaluates the one-loop amplitude
numerically~\cite{Hirschi:2011pa}, with the rational terms and counterterms
of the new vertex~\cite{Ossola:2008xq,Draggiotis:2009yb} derived by us
and added to its UFO model. Both panels show only the finite parts.
The real-emission correction agrees within the Monte Carlo uncertainty,
and the virtual correction to better than $10^{-8}$.

\begin{figure}[t]
  \centering
  \includegraphics{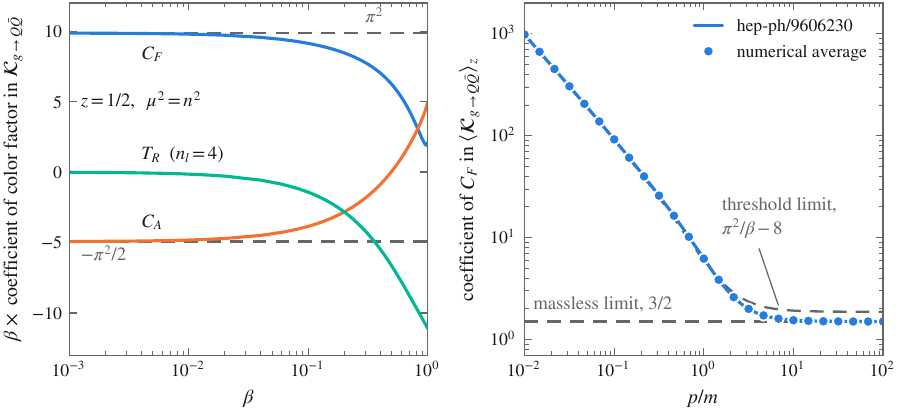}
  \caption{Validation of the known limits of the correction $\mathcal{K}_{g\to Q\bar{Q}}$
    of Eq.~\eqref{eq:Ksplit} at vanishing photon energy, with $\mu^2=n^2$.
    See the main text for details.}
  \label{fig:limit}
\end{figure}
\begin{figure}[t]
  \centering
  \includegraphics{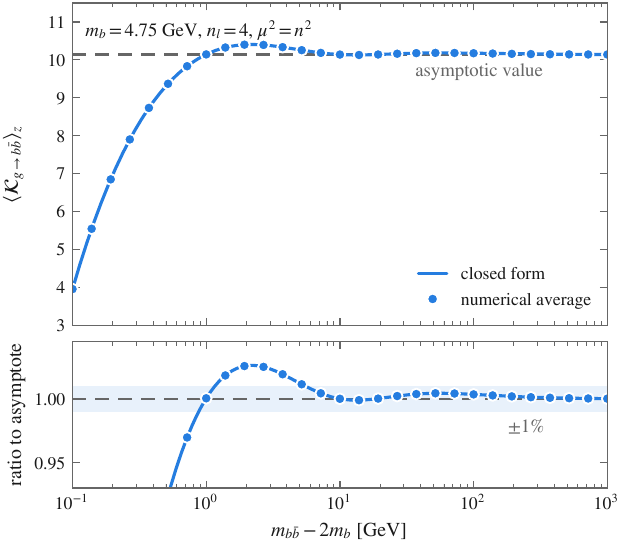}
  \caption{The correction of Eq.~\eqref{eq:Ksplit} averaged over $z$ at vanishing photon
    energy for bottom quarks, as a function of the mass of the pair measured from the
    threshold, with $\mu^2=n^2$. The dashed line is the asymptotic result from
    Eq.~\eqref{eq:krrnabasym}. See the main text for details.}
  \label{fig:avg}
\end{figure}
Figure~\ref{fig:limit} compares the individual coefficients of Eq.~\eqref{eq:Ksplit}
at vanishing photon energy, with $\mu^2=n^2$. The left panel shows the coefficient
of each color factor times the velocity $\beta$ of the quarks in the rest frame
of the pair, at $z=1/2$. The dashed lines show the known Coulomb terms, which
the coefficients approach near threshold. The value of the abelian coefficient,
$C_F$, is $\pi^2$, that of the non-abelian coefficient, $C_A$, is $-\pi^2/2$.
The terms originating in the quark loops do not contribute in this limit.
The right panel of Fig.~\ref{fig:limit} shows the coefficient of $C_F$,
averaged over $z$ as in Eq.~\eqref{eq:krravg}, as a function of the magnitude, $p$,
of the momentum  of the quarks in units of their mass. This is the known correction
to the decay of a vector current into massive quarks~\cite{Kallen:1955fb,
  Jersak:1981sp,Schwinger:1989ka}, Eq.~\eqref{eq:krrab}, shown in the form
of Ref.~\cite{Chetyrkin:1996cf} with its limits at threshold and for massless quarks.
This tests the numerical integration of the real-emission correction, with
the soft singularity subtracted, which agrees with the analytic result to within
$2\cdot10^{-5}$ over the whole range.

Figure~\ref{fig:avg} shows the correction averaged over $z$ for bottom quarks with
$m_b=4.75$~GeV and $n_l=4$, as a function of the mass of the pair measured from the threshold.
The line is the closed form of Eqs.~\eqref{eq:krrab} and~\eqref{eq:krrnabcombg}, the dots
are numerical averages, and the dashed line is the asymptotic value of Eq.~\eqref{eq:krrnabasym}.
The lower panel shows the ratio to the asymptotic value, with a band of one percent.
The numerical results agree with the closed form to better than $10^{-3}$, the effect of the
small photon energy kept in the numerical calculation. The correction rises by up to 2.6\%
above its asymptotic value near a pair mass of 12~GeV and falls steeply within about 1~GeV
of the threshold, where the Coulomb exchange dominates.

\begin{figure}[t]
\centering
\includegraphics[width=0.55\textwidth]{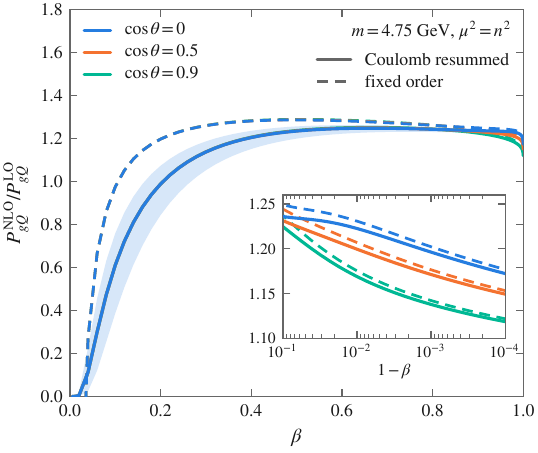}
\caption{Ratio of the splitting function at next-to-leading and at leading order,
  Eq.~\eqref{eq:coulomb_res}, as a function of the velocity $\beta$
  of the quarks in the rest frame of the pair with $\mu^2=n^2$, for different values
  of $\cos\theta$. See the main text for details.}
\label{fig:coulomb-resum}
\end{figure}
Figure~\ref{fig:coulomb-resum} shows the ratio of the Coulomb-resummed
result of Eq.~\eqref{eq:coulomb_res} to the leading order expression in
Eq.~\eqref{eq:pgq_lo} as a function of the quark velocity in the rest frame
of the pair with $\mu^2=n^2$. We use $m=4.75$~GeV and $\alpha_s(M_Z)=0.118$.
The dashed lines are the fixed-order results, and the solid lines include
the resummation of the Coulomb exchange. The colors correspond to the
decay angles $\cos\theta=0$ (blue), $\cos\theta=0.5$ (orange),
and $\cos\theta=0.9$ (green), with the real-emission correction computed
in the radiation kinematics. The band shows the variation of the
Coulomb scale $\mu_C$ by a factor of two at $\cos\theta=0$.
The inset shows the region near $\beta=1$, where the curves for different
decay angles separate.
The difference to the analytic result for the ratio of averages
\begin{equation}\label{eq:coulomb_res_ratio_analytic}
  \mathcal{S}(\beta)\,\bigg[1+\frac{\alpha_s(\mu)}{2\pi}\bigg(
  \avg{\mathcal{K}_V^{(0)}+\mathcal{K}_R^{(0)}-\mathcal{K}_g^{(0)}}_z
  +\frac{\pi^2}{6\beta}\bigg)\bigg]\;,
\end{equation}
is at most 0.002 up to $\beta=0.7$, making Eq.~\eqref{eq:coulomb_res_ratio_analytic}
an excellent approximation for practical applications.

\section{Outlook}
\label{sec:outlook}
We have presented a calculation of the gluon to heavy quark splitting
at next-to-leading order in the strong coupling. A field theoretically consistent
definition was achieved by analyzing the reaction in the background of a
color octet scalar compensator field, a construction inspired by the
Stueckelberg mechanism. As the polarization of the splitting off-shell gluon
is ill-defined, we probe the transverse structure of the reaction with the help
of an auxiliary photon with vanishing energy. In the massless limit, this method
reproduces the known one-loop $g\to q\bar{q}$ and $g\to gg$ splitting functions.
The abelian part of the higher-order corrections is the known
K{\"a}ll{\'e}n-Sabry result for the heavy quark current. The complete correction
has the correct behavior in the known Coulomb limit, and we have improved our
prediction by resumming the corresponding enhancements into a Sommerfeld
suppression factor. Since the splitting probability is defined as a ratio of
on-shell matrix elements, our new technique can be used in the future to compute
corrections at higher orders in the perturbative expansion. 

The next-to-leading order corrections, averaged over the decay angle of the quarks,
assume a simple form that can be used for analytical and numerical calculations.
It will be of particular interest in the context of parton showers, where
it has the potential to both reduce the $g\to b\bar{b}$ splitting rate at
LEP energies (due to the typically low heavy-quark velocity), and enhance
the $g\to b\bar{b}$ splitting rate at the LHC (due to the typically large
hierarchy $n^2/m^2$). Away from threshold, the result also applies to the
splitting of gluons into top quarks at high energies.

\section*{Acknowledgments}
\noindent
We thank John Campbell for discussions on the structure of the scalar
one-loop box integrals, Bogdan Dobrescu for discussions on the
Stueckelberg mechanism, and Christian Preuss for pointing us
to Refs.~\cite{Jimenez:2014aa,Sjostrand:2014aa}. We are grateful
to Aneesh Manohar, Simone Marzani and Stephen Parke for comments
on the manuscript.

This manuscript has been authored by Fermi Forward Discovery Group, LLC
under Contract No. 89243024CSC000002 with the U.S.\ Department of Energy,
Office of Science, Office of High Energy Physics.
The work of S.H.\ was supported by the U.S. Department of Energy,
Office of Science, Office of Advanced Scientific Computing Research,
Scientific Discovery through Advanced Computing (SciDAC-5) program,
grant “NeuCol”. 
Research at the Perimeter Institute is supported by the Government of
Canada through the Department of Innovation, Science and Industry Canada, and by the
Province of Ontario through the Ministry of Colleges and Universities. 
B.A.\ was supported in part by the Canadian AI Safety Institute
Research Program at CIFAR. 

This research used the Anthropic Opus~5.5 and Fable~5.2
LLMs~\cite{Anthropic:2026aa} for analytical and numerical calculations,
plotting, and verification of the manuscript.

\appendix
\section{Non-abelian real-emission corrections to the production process}
\label{sec:real_nab_production}
The production correction ${\cal P}^{\rm(nab)}$ in Eq.~\eqref{eq:PnabS} is simplest to compute
in the light-like axial gauge, as it eliminates the contact term of diagram ${\mathcal{M}}_c$.
Using the abbreviations $\delta_s=\st_{12}-\st_{13}$ and $\delta_z=z_2-z_3$, the result
can be written as
\begin{equation}\label{eq:S}
  \frac{{\cal P}^{\rm(nab)}}{C_AT_R}=\mathcal{S}_{bb}+\mathcal{S}_{dd}+\mathcal{S}_{bd}+
  \frac{1}{1-\eps}\bigg(\frac{\mathcal{N}_b^{(0)}}{D_b}+\frac{C_b(z_2,z_3)}{\st_{12}D_b}+\frac{C_b(z_3,z_2)}{\st_{13}D_b}
  +\frac{\mathcal{N}_d^{(0)}}{D_d}+\frac{C_d(z_2,z_3)}{\st_{12}D_d}+\frac{C_d(z_3,z_2)}{\st_{13}D_d}\bigg)\;,
\end{equation}
with the squares
\begin{equation}\label{eq:Ssq}
  \begin{split}
  \mathcal{S}_{bb}=&\;\frac{2\,s_{123}^2\,(1-z_1)^2\,\sigma}{z_1\,s_{23}\,D_b^2}
  \bigg[1-\frac{2}{1-\eps}\bigg(\frac{z_2z_3}{(1-z_1)^2}-\frac{m^2}{s_{23}}\bigg)\bigg]\;,\\
  \mathcal{S}_{dd}=&\;\frac{s_{123}^2\,z_1^2}{2\,s_{23}^2\,D_d^2}\,\bigg[s_{23}^2-\bigg(\delta_s-\frac{\delta_z\,s_{123}}{1-z_1}\bigg)^2+\frac{4z_1\,s_{23}\,s_{123}}{1-z_1}\bigg]\;,\\
  \mathcal{S}_{bd}=&\;\frac{s_{123}^2}{2(1-\eps)\,s_{23}^2\,D_bD_d}\,\bigg[4z_1\,s_{23}\,\sigma-(1-z_1)^2\bigg(\delta_s-\frac{\delta_z\,s_{123}}{1-z_1}\bigg)^2-(1+z_1)\,s_{23}\bigg(\delta_s-\frac{\delta_z\,s_{123}}{1-z_1}\bigg)\delta_z\bigg]\;,
  \end{split}
\end{equation}
and the interference terms
\begin{equation}\label{eq:Nb}
  \begin{split}
  C_b(z_2,z_3)=&\;-\frac{s_{123}\,\tau_2}{2\,s_{23}\,z_1}\,\Big[(s_{123}+s_{23})\big(z_2^2+z_3^2-\eps\,(1-z_1)\big)
  +s_{23}\,z_1(z_1+2z_2)+4m^2(1-z_1)\Big]\;,\\
  \mathcal{N}_b^{(0)}=&\;\frac{s_{123}}{2\,s_{23}^2}\,\bigg\{(1-z_1)^2\,\bigg(\delta_s^2+\frac{2\eps s_{123}s_{23}}{z_1}\bigg)
  +\bigg[s_{123}^2-\bigg(\frac{3}{z_1}+\frac{2z_1}{1-z_1}\bigg)s_{123}s_{23}+\frac{1+3z_1}{z_1}\,s_{23}^2\bigg]\delta_z^2
  \\
  &+\Big[(3z_1-1)\,s_{23}-2(1-z_1)\,s_{123}\Big]\delta_s\delta_z
    +(8m^2-2\eps s_{23})\bigg[\frac{1-z_1^2}{z_1}\,s_{23}-2s_{123}\frac{(1-z_1)^2}{z_1}\bigg]\\
  &+\frac{s_{23}}{z_1}\Big[(1+z_1)(1+z_1^2)\,s_{23}-(1-z_1)(3-2z_1+3z_1^2)\,s_{123}\Big]\bigg\}\;,
  \end{split}
\end{equation}
and
\begin{equation}\label{eq:Nd}
  \begin{split}
  C_d(z_2,z_3)=&\;\frac{s_{123}}{2\,s_{23}\,(1-z_1)}\,\Big\{\tau_2\Big[s_{123}\big((1-z_3)^2+z_2^2-\eps\,z_1\big)-s_{23}\,(1-z_1)(1-z_3)\Big]\\
  &\qquad\qquad\qquad+2m^2z_1\Big[2z_2\,s_{123}-(1-z_1)\,s_{23}\Big]\Big\}\;,\\
  \mathcal{N}_d^{(0)}=&\;\frac{s_{123}}{2\,s_{23}^2}\,\bigg\{(1+z_1^2-2\eps z_1)\,\bigg(\delta_s-\frac{\delta_z\,s_{123}}{1-z_1}\bigg)^2+2(1+z_1)\,s_{23}\bigg(\delta_s-\frac{\delta_z\,s_{123}}{1-z_1}\bigg)\delta_z-8m^2z_1\,s_{23}\\
  &-s_{23}\,(s_{123}-s_{23})\,\delta_z^2-\frac{s_{23}}{1-z_1}\Big[(1+3z_1)(1+z_1^2-2\eps z_1)\,s_{123}-(1+z_1)^2(1-z_1)\,s_{23}\Big]\bigg\}\;.
  \end{split}
\end{equation}
In $C_b(z_3,z_2)$ and $C_d(z_3,z_2)$ the fractions $z_2$ and $z_3$ are exchanged,
such that $\tau_2\to\tau_3$. $\mathcal{N}_b^{(0)}$, $\mathcal{N}_d^{(0)}$
and the numerators of Eq.~\eqref{eq:Ssq} do not depend on $y$.
The auxiliary quantities are
\begin{equation}\label{eq:prod_aux}
  \begin{aligned}
    D_b=&\;2\,p_1n=s_{123}-s_{23}+z_1\,y\;,\qquad
    &D_d=&\;2\,p_{23}n-s_{23}=s_{123}+(1-z_1)\,y\;,\\
    \tau_2=&\;z_2\,s_{123}-(1-z_3)\,s_{23}\;,\qquad
    &\tau_3=&\;z_3\,s_{123}-(1-z_2)\,s_{23}\;,\\
    y=&\;2\,q\,p_{123}=n^2-s_{123}\;,\qquad
    &\sigma=&\;(1-z_1)\,s_{123}-s_{23}\;.
  \end{aligned}
\end{equation}

\section{The subtraction term $\mathcal{K}_g$}
\label{sec:Kg}
This appendix provides the subtraction term $\mathcal{K}_g$
introduced in Eq.~\eqref{eq:Ksplit}. It is defined as
\begin{equation}\label{eq:Kgdef}
  \mathcal{K}_g=\sum_e\int{\rm d}\Phi_{+1}^{(e)}\;\omega_e\;
  16\pi^2\frac{\avg{P^{(g)}}/s_{123}^2}{P_{gQ}(\hat{z})/\hat{s}_{23}}\;.
\end{equation}
If the heavy quark pair is quasi-collinear,
$s_{23}\ll\st_{12},\st_{13}$, the squared real-emission amplitude
for $S\to\gamma gQ\bar{Q}$ in Fig.~\ref{fig:real-emission} factorizes
into the squared amplitude for $S\to\gamma gg$ with on-shell gluons
and the leading-order splitting function for $g\to Q\bar{Q}$.
$\mathcal{K}_g$ evaluates this product at on-shell momenta, which
conserve four momentum, obtained by the projection
$\bar{p}_{23}=p_{23}-y_{23,1}/(1-y_{23,1})\,p_1$,
$\bar{p}_1=p_1/(1-y_{23,1})$,
where $y_{23,1}=s_{23}/(2p_1p_{23}+s_{23})$~\cite{Catani:1996vz}:
\begin{equation}\label{eq:gproj}
  \begin{split}
  \frac{\avg{P^{(g)}}}{C_AT_R}=&\;\frac{1-2(z'(1-z')-\mu_Q^{\prime2})}{2n^2s_{23}}\;
  s_{123}^2\,\bar{\mathcal{R}}(\bar{y}_{12},\bar{y}_{1q})\;,
  \qquad
  \bar{y}_{12}=\frac{2\bar{p}_1\bar{p}_{23}}{n^2}\;,
  \qquad
  \bar{y}_{1q}=\frac{2\bar{p}_1q}{n^2}\;.
  \end{split}
\end{equation}
Here, $z'=(p_2q)/(p_{23}q)$, and $\mu_Q^{\prime2}=m^2/s_{23}$.
The quantity $\bar{\mathcal{R}}$ is the squared amplitude for $S\to\gamma gg$,
relative to that for $S\to\gamma g$, as a function of the scaled invariants
$y_{ij}=2p_ip_j/n^2$:
\begin{equation}\label{eq:Rbar}
  \begin{split}
  \bar{\mathcal{R}}(y_{12},y_{1q})
  =&\;\frac{4\,y_{1q}\,y_{2q}}{y_{12}\,(y_{12}+y_{1q})^2\,(y_{12}+y_{2q})^2\,(1-y_{12})^2}\\
  &\;\times\bigg[\,2\Big(y_{12}\,(y_{12}+2y_{1q})(2-2y_{1q}+y_{1q}^2)+(1-y_{1q}+y_{1q}^2)^2\Big)\\
  &\;\qquad-y_{12}^2\,(3-3y_{1q}+y_{1q}^2)-(1-y_{1q}+y_{1q}^2)^2-y_{12}\,y_{1q}\,(5-5y_{1q}+2y_{1q}^2)\bigg]\;.
  \end{split}
\end{equation}
Note that momentum conservation enforces $y_{2q}=1-y_{12}-y_{1q}$,
and that the momentum of the scalar, $n$, and of the photon, $q$,
are unchanged by the projection. Equation~\eqref{eq:Kgdef} is finite
in four dimensions and can be integrated directly. At vanishing
photon energy, the $z$-average of $\mathcal{K}_g$ is given by 
\begin{equation}\label{eq:krrKgend}
  \avg{\mathcal{K}_g^{(0)}}_z=
  \frac{4C_A}{3\beta\,(3-\beta^2)}\,
  \bigg(L-2\beta-\frac{2}{3}\beta^3\bigg)\;.
\end{equation}

\section{Momentum mapping and phase-space parametrization}
\label{sec:phase_space}
\begin{figure}[t]
\includegraphics[width=\textwidth]{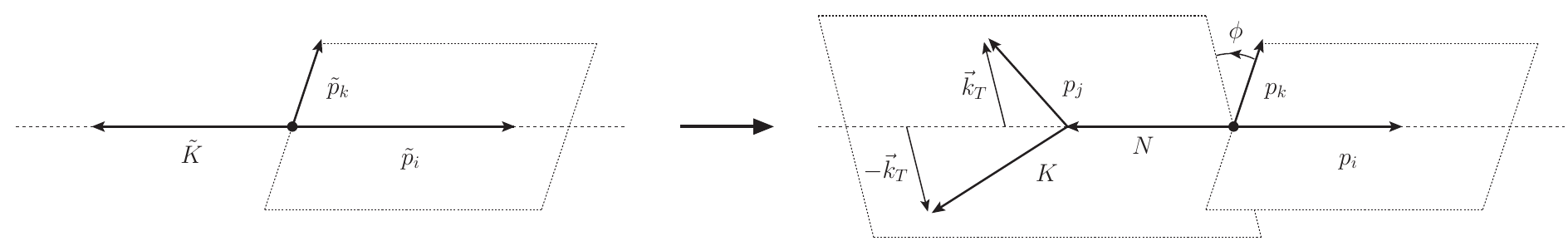}
\includegraphics[width=\textwidth]{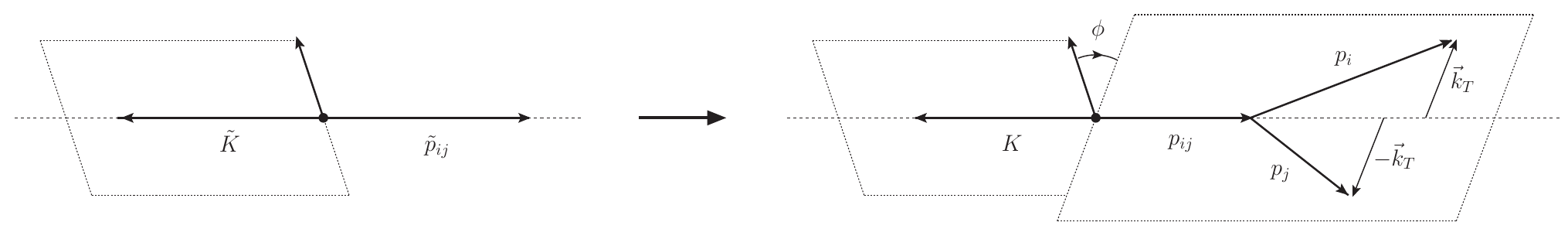}
\caption{Top: Sketch of the radiation kinematics in final-state evolution.
The momentum $p_k$ is unaltered by the mapping and only acts
as a reference for the azimuthal angle $\phi$.
Bottom: Sketch of the splitting kinematics in final-state evolution.
The unlabeled momentum is unaltered by the mapping and only acts
as a reference direction to define the azimuthal angle $\phi$.
\label{fig:ff_kinematics}}
\end{figure}
The radiation kinematics used in our calculation has been introduced
as an extension of the identified particle momentum mapping of~\cite{Catani:1996vz}
in~\cite{Assi:2023rbu}. Here we provide a brief summary to make the present
manuscript self-contained. The mapping algorithm is sketched in Fig.~\ref{fig:ff_kinematics} (top).
The momenta $\tilde{K}$ and $\tilde{p}_{ij}$ are mapped to the momenta
$K$, $p_i$ and $p_j$, while $\tilde{p}_k$ acts as a spectator that defines
the azimuthal direction. In the present calculation, we assign particle $i$
to a heavy quark, and particle $j$ to the final-state gluon, which simplifies
the expressions in Ref.~\cite{Assi:2023rbu} considerably. The momentum
$K$ is identified with the combined system of the Stueckelberg scalar
and the photon, $K=-n+q$, and absorbs the recoil in the splitting.
We define $N^\mu=K^\mu+p_j^\mu$ and the variables
\begin{equation}
  \mu_{i}^2=\frac{m_{i}^2}{2\tilde{p}_{ij}\tilde{K}}\;,\qquad
  \bar{\mu}_{i}^2=\frac{2\mu_{i}^2}{1+v_{\tilde{p}_{ij}\tilde{K}}}\;,\qquad
  \kappa=\frac{\tilde{K}^2}{2\tilde{p}_{ij}\tilde{K}}\;,\qquad
  \bar{\kappa}=\frac{2\kappa}{1+v_{\tilde{p}_{ij}\tilde{K}}}\;,
\end{equation}
where $v_{\tilde{p}_{ij}\tilde{K}}$ is the relative velocity between
$\tilde{p}_{ij}$ and $\tilde{K}$. The scalar invariants after the splitting
are defined in terms of the energy fraction, $x$
\begin{equation}\label{eq:def_z_n_rad}
  2p_iN=x\,2\tilde{p}_{ij}\tilde{K}\;,\qquad
  N^2=\big(1-x+\kappa\big)\,2\tilde{p}_{ij}\tilde{K}\;.
\end{equation}
The momentum of the radiator after the emission is
\begin{equation}\label{eq:def_pi_rad}
  p_i^\mu=\bar{x}\,\tilde{p}_{ij}^\mu+\frac{\mu_i^2(1-\bar{x}^2)}{
  \bar{x}\,v_{\tilde{p}_{ij}\tilde{K}}}\left(\tilde{K}^\mu-\bar{\kappa}\,\tilde{p}_{ij}^\mu\right)\;,
\end{equation}
where
\begin{equation}
  \bar{x}=\frac{x+2\mu_i^2}{1+v_{\tilde{p}_{ij}\tilde{K}}+2\mu_{i}^2}
  +\sqrt{\bigg(\frac{x+2\mu_i^2}{1+v_{\tilde{p}_{ij}\tilde{K}}+2\mu_{i}^2}\bigg)^2
  -\frac{2\mu_i^2(1+\bar{\kappa})}{1+v_{\tilde{p}_{ij}\tilde{K}}+2\mu_{i}^2}}\;.
\end{equation}
We define the variable
\begin{equation}
    \bar{v}=
    \frac{\displaystyle \frac{2\,v\,x}{1+v_{\tilde{p}_{ij}\tilde{K}}}
    -\frac{\bar{\mu}_i^2}{\bar{x}}\bigg(1-\bar{x}+\bar{\kappa}-\frac{\bar{\kappa}}{\xi}\bigg)}{
    \displaystyle \bar{x}\,-\frac{\bar{\mu}_i^2}{\bar{x}}\frac{1-\bar{x}+\bar{\kappa}}{\xi}}\;,
    \qquad\text{where}\qquad
    \xi=\frac{2}{1+v_{\tilde{p}_{ij}\tilde{K}}}\,
    \frac{1-x+\kappa}{1-\bar{x}+\bar{\kappa}}\;,
\end{equation}
and where $v=(p_ip_j)/(p_iN)$ is defined as in the massless case~\cite{Catani:1996vz,Herren:2022jej}. 
In terms of these quantities, the gluon momentum is given by
\begin{equation}\label{eq:def_pj_rad}
  p_j^\mu=\frac{1-x}{v_{\tilde{p}_{ij}\tilde{K}}\xi}\left(\tilde{p}_{ij}^\mu-\bar{\mu}_i^2\tilde{K}^\mu\right)
  +\bar{v}\,\frac{1+v_{\tilde{p}_{ij}\tilde{K}}}{2v_{\tilde{p}_{ij}\tilde{K}}}\left[\left(\tilde{K}^\mu-\bar{\kappa}\tilde{p}_{ij}^\mu\right)
  -\frac{1-\bar{x}+\bar{\kappa}}{\xi}\left(\tilde{p}_{ij}^\mu-\bar{\mu}_{i}^2\tilde{K}^\mu\right)\right]
  +k_\perp^\mu\;,
\end{equation}
where
\begin{equation}
    {\rm k}_\perp^2=\tilde{p}_{ij}\tilde{K}(1+v_{\tilde{p}_{ij}\tilde{K}})\,
    \bar{v}\left[\left(1-\frac{\bar{v}}{\xi}\right)(1-\bar{x})
    -\frac{1-\xi+\bar{v}}{\xi}\,\bar{\kappa}\,\right]\;.
\end{equation}
The generation of a reference direction for the azimuthal angle and the phase-space
factorization are described in Ref.~\cite{Assi:2023rbu}.
The single-emission phase space element reads
\begin{equation}\label{eq:emission_phase_space_if}
  {\rm d}\Phi_{+1}(\tilde{p}_a,\tilde{p}_b;\ldots,\tilde{p}_{ij},\ldots;p_i,p_j)=
  \bigg(\frac{2\tilde{p}_{ij}\tilde{K}}{16\pi^2}\bigg)^{1-\eps}\,
  \bigg(\frac{v_{p_i,N}}{v_{\tilde{p}_{ij},\tilde{K}}}\bigg)^{1-2\eps}
  \frac{\big(x(1-x)\big)^{1-2\eps}}{
      (1-x+\kappa)^{1-\eps}}\,
      {\rm d}x\,\frac{{\rm d}\Omega_{j,N}^{2-2\eps}}{4\pi}\;.
\end{equation}

The second type of kinematics used in our calculation is the splitting kinematics
sketched in Fig.~\ref{fig:ff_kinematics} (bottom). We use the variables of 
Ref.~\cite{Catani:2002hc}, in particular
\begin{equation}\label{eq:def_y_z_cdst}
    y=\frac{p_ip_j}{p_ip_j+p_iK+p_jK}\;,
    \qquad
    x=\frac{p_iK}{p_iK+p_jK}\;,
\end{equation}
and we define the scaled masses
\begin{equation}
    \mu_i^2=\frac{m_i^2}{2\tilde{p}_{ij}\tilde{K}}\;,\qquad
    \bar{\mu}_{i}^2=\frac{2\mu_{i}^2}{1+v_{\tilde{p}_{ij},\tilde{K}}}\;,\qquad
    \kappa=\frac{\tilde{K}^2}{2\tilde{p}_{ij}\tilde{K}}\;,\qquad
    \bar{\kappa}=\frac{2\kappa}{1+v_{\tilde{p}_{ij},\tilde{K}}}\;.
\end{equation}
We also introduce the variables $\alpha_{ij}=y+\mu_i^2$ and
$\bar{\alpha}_{ij}=2\alpha_{ij}/(1+v_{\tilde{p}_{ij},\tilde{K}})$.
In terms of these quantities
\begin{equation}
  \begin{split}
    x_{ij}=&\;\frac{1}{2\bar{\alpha}_{ij}}\Bigg(
    \frac{1+\bar{\alpha}_{ij}}{1+\bar{\kappa}}+\bar{\mu}_{i}^2
    -\sqrt{\left(\frac{1-\bar{\alpha}_{ij}}{1+\bar{\kappa}}+\bar{\mu}_{i}^2\right)^2
      -\frac{4\bar{\alpha}_{ij}\bar{\kappa}}{(1+\bar{\kappa})^2}}\;\Bigg)\;,\qquad
    \bar{x}_{ij}=\frac{2x_{ij}}{1+v_{\tilde{p}_{ij},\tilde{K}}}\;,\\
    \bar{x}=&\;\frac{\displaystyle x\big(1-\alpha_{ij}+\mu_{i}^2\big)
    -\big(\alpha_{ij}+\mu_i^2\big)
    \frac{\bar{x}_{ij}\kappa}{1-\bar{x}_{ij}\alpha_{ij}+\bar{\mu}_{i}^2}}{\displaystyle
    \frac{1-\bar{x}_{ij}\alpha_{ij}+\bar{\mu}_{i}^2}{\bar{x}_{ij}}
    -\frac{\bar{x}_{ij}\alpha_{ij}\kappa}{1-\bar{x}_{ij}\alpha_{ij}+\bar{\mu}_{i}^2}}\;,
  \end{split}
\end{equation}
the momenta after the splitting are given by
\begin{equation}
  \begin{split}
    p_i^\mu=&\;\bar{x}\;
    \frac{\tilde{p}_{ij}^\mu-\bar{\mu}_i^2\tilde{K}^\mu}{
      \bar{x}_{ij}\,v_{\tilde{p}_{ij},\tilde{K}}}\,
    +\Big(y(1-\bar{x})+(2-\bar{x})\mu_i^2\Big)\,
    \frac{\tilde{K}^\mu-\bar{\kappa}\,\tilde{p}_{ij}^\mu}{
      v_{\tilde{p}_{ij},\tilde{K}}/x_{ij}}
    +k_\perp^\mu\;,\\
    p_j^\mu=&\;(1-\bar{x})\;
    \frac{\tilde{p}_{ij}^\mu-\bar{\mu}_{i}^2\tilde{K}^\mu}{
      \bar{x}_{ij}\,v_{\tilde{p}_{ij},\tilde{K}}}\,
    +\Big(y\,\bar{x}
       -(1-\bar{x})\mu_i^2\Big)\,
    \frac{\tilde{K}^\mu-\bar{\kappa}\,\tilde{p}_{ij}^\mu}{
      v_{\tilde{p}_{ij},\tilde{K}}/x_{ij}}
    -k_\perp^\mu\;.
  \end{split}
\end{equation}
The transverse momentum squared is given by
\begin{equation}
  {\rm k}_\perp^2=2\tilde{p}_{ij}\tilde{K}\,
  \Big[\,\bar{x}(1-\bar{x})\alpha_{ij}
    -(1-\bar{x})\mu_i^2\,\Big]\;.
\end{equation}
The construction of the transverse momentum vector and the
phase-space factorization are described in Ref.~\cite{Assi:2023rbu}.
The single-emission phase-space element reads
\begin{equation}\label{eq:emission_phase_space_fi_split}
  \begin{split}
    {\rm d}\Phi_{+1}(\tilde{p}_a,\tilde{p}_b;\tilde{p}_1,\ldots,
      \tilde{p}_{ij},\ldots,\tilde{p}_n;p_i,p_j)=
    \bigg(\frac{2\tilde{p}_{ij}\tilde{K}}{16\pi^2}\bigg)^{1-\eps}\,
    \bigg(\frac{v_{p_{ij},K}}{v_{\tilde{p}_{ij},\tilde{K}}}\bigg)^{1-2\eps}
    \frac{(y(1-y))^{1-2\eps}}{
    \big(y+\mu_i^2\big)^{1-\eps}}\,
    {\rm d}y\,\frac{{\rm d}\Omega_{i,ij}^{2-2\eps}}{4\pi}\;.
  \end{split}
\end{equation}
By replacing the spectator momentum $K$ with the momentum of the second
heavy quark, we obtain the second kinematics parametrization, which is
equivalent to the method used in Ref.~\cite{Catani:2002hc}.

\bibliographystyle{apsrev4-1}
\bibliography{main}
\end{document}